\pdfoutput=1
\PassOptionsToPackage{unicode}{hyperref}
\PassOptionsToPackage{hyphens}{url}
\PassOptionsToPackage{dvipsnames,svgnames,x11names}{xcolor}
\documentclass[
  english]{bkaqmd}
\usepackage{xcolor}
\usepackage{amsmath,amssymb}
\usepackage{iftex}
\ifPDFTeX
  \usepackage[T1]{fontenc}
  \usepackage[utf8]{inputenc}
  \usepackage{textcomp} 
\else 
  \usepackage{unicode-math} 
  \defaultfontfeatures{Scale=MatchLowercase}
  \defaultfontfeatures[\rmfamily]{Ligatures=TeX,Scale=1}
\fi
\usepackage{lmodern}
\ifPDFTeX\else
\fi
\IfFileExists{upquote.sty}{\usepackage{upquote}}{}
\IfFileExists{microtype.sty}{
  \usepackage[]{microtype}
  \UseMicrotypeSet[protrusion]{basicmath} 
}{}
\makeatletter
\ifx\paragraph\undefined\else
  \let\oldparagraph\paragraph
  \renewcommand{\paragraph}{
    \@ifstar
      \xxxParagraphStar
      \xxxParagraphNoStar
  }
  \newcommand{\xxxParagraphStar}[1]{\oldparagraph*{#1}\mbox{}}
  \newcommand{\xxxParagraphNoStar}[1]{\oldparagraph{#1}\mbox{}}
\fi
\ifx\subparagraph\undefined\else
  \let\oldsubparagraph\subparagraph
  \renewcommand{\subparagraph}{
    \@ifstar
      \xxxSubParagraphStar
      \xxxSubParagraphNoStar
  }
  \newcommand{\xxxSubParagraphStar}[1]{\oldsubparagraph*{#1}\mbox{}}
  \newcommand{\xxxSubParagraphNoStar}[1]{\oldsubparagraph{#1}\mbox{}}
\fi
\makeatother

\usepackage{longtable,booktabs,array}
\usepackage{calc} 
\usepackage{etoolbox}
\makeatletter
\patchcmd\longtable{\par}{\if@noskipsec\mbox{}\fi\par}{}{}
\makeatother
\IfFileExists{footnotehyper.sty}{\usepackage{footnotehyper}}{\usepackage{footnote}}
\makesavenoteenv{longtable}
\usepackage{graphicx}
\makeatletter
\newsavebox\pandoc@box
\newcommand*\pandocbounded[1]{
  \sbox\pandoc@box{#1}%
  \Gscale@div\@tempa{\textheight}{\dimexpr\ht\pandoc@box+\dp\pandoc@box\relax}%
  \Gscale@div\@tempb{\linewidth}{\wd\pandoc@box}%
  \ifdim\@tempb\p@<\@tempa\p@\let\@tempa\@tempb\fi
  \ifdim\@tempa\p@<\p@\scalebox{\@tempa}{\usebox\pandoc@box}%
  \else\usebox{\pandoc@box}%
  \fi%
}
\def\fps@figure{htbp}
\makeatother

\ifLuaTeX
\usepackage[bidi=basic,shorthands=off]{babel}
\else
\usepackage[bidi=default,shorthands=off]{babel}
\fi
\ifLuaTeX
  \usepackage{selnolig} 
\fi

\usepackage{amsmath,amssymb,bm,booktabs,graphicx,float,needspace}
\usepackage{etoolbox}
\makeatletter
\newcommand{\nmcontinue}{\@afterindentfalse\@afterheading}
\AfterEndEnvironment{equation}{\nmcontinue}
\AfterEndEnvironment{equation*}{\nmcontinue}
\AfterEndEnvironment{displaymath}{\nmcontinue}
\AfterEndEnvironment{align}{\nmcontinue}
\AfterEndEnvironment{align*}{\nmcontinue}
\AfterEndEnvironment{gather}{\nmcontinue}
\AfterEndEnvironment{gather*}{\nmcontinue}
\AfterEndEnvironment{multline}{\nmcontinue}
\makeatother
\makeatletter
\@for\bka@env:=theorem,lemma,corollary,proposition,remark,refremark,definition,example,solution,refsolution\do{%
  \expandafter\let\csname\bka@env\endcsname\relax
  \expandafter\let\csname end\bka@env\endcsname\relax
  \expandafter\let\csname c@\bka@env\endcsname\relax}
\@ifpackageloaded{amsthm}{}{}
\makeatother
\makeatletter
\AtBeginDocument{%
  \@ifundefined{c@theorem}{}{%
    \@ifundefined{c@proposition}{}{\let\c@proposition\c@theorem}%
    \@ifundefined{c@corollary}{}{\let\c@corollary\c@theorem}%
    \@ifundefined{c@lemma}{}{\let\c@lemma\c@theorem}%
    \@ifundefined{c@refremark}{}{\let\c@refremark\c@theorem}}%
  \@ifundefined{c@theorem}{}{\counterwithout{theorem}{section}}%
  \@ifundefined{c@proposition}{}{\counterwithout{proposition}{section}}%
  \@ifundefined{c@corollary}{}{\counterwithout{corollary}{section}}%
  \@ifundefined{c@lemma}{}{\counterwithout{lemma}{section}}%
  \@ifundefined{c@refremark}{}{\counterwithout{refremark}{section}}}
\makeatother
\makeatletter
\@ifpackageloaded{caption}{}{\usepackage{caption}}
\AtBeginDocument{%
\ifdefined\contentsname
  \renewcommand*\contentsname{Table of contents}
\else
  \newcommand\contentsname{Table of contents}
\fi
\ifdefined\listfigurename
  \renewcommand*\listfigurename{List of Figures}
\else
  \newcommand\listfigurename{List of Figures}
\fi
\ifdefined\listtablename
  \renewcommand*\listtablename{List of Tables}
\else
  \newcommand\listtablename{List of Tables}
\fi
\ifdefined\figurename
  \renewcommand*\figurename{Figure}
\else
  \newcommand\figurename{Figure}
\fi
\ifdefined\tablename
  \renewcommand*\tablename{Table}
\else
  \newcommand\tablename{Table}
\fi
}
\@ifpackageloaded{float}{}{\usepackage{float}}
\floatstyle{ruled}
\@ifundefined{c@chapter}{\newfloat{codelisting}{h}{lop}}{\newfloat{codelisting}{h}{lop}[chapter]}
\floatname{codelisting}{Listing}

\usepackage{amsthm}
\theoremstyle{plain}
\newtheorem{theorem}{Theorem}[section]
\theoremstyle{plain}
\newtheorem{corollary}{Corollary}[section]
\theoremstyle{plain}
\newtheorem{lemma}{Lemma}[section]
\theoremstyle{plain}
\newtheorem{proposition}{Proposition}[section]
\theoremstyle{remark}
\AtBeginDocument{}

\newtheorem{refremark}{Remark}[section]

\makeatother
\makeatletter
\@ifpackageloaded{caption}{}{\usepackage{caption}}
\@ifpackageloaded{subcaption}{}{\usepackage{subcaption}}
\makeatother
\usepackage{bookmark}
\IfFileExists{xurl.sty}{\usepackage{xurl}}{} 
\hypersetup{
  pdftitle={Robust Rao's score tests for the correlation of the errors in seemingly unrelated regressions},
  pdflang={en},
  pdfkeywords={Breusch-Pagan test, correlation matrix, density power
divergence, elliptical distribution, multivariate regression, Rao's
score test, seemingly unrelated regressions},
  colorlinks=true,
  linkcolor={blue},
  filecolor={Maroon},
  citecolor={Blue},
  urlcolor={Blue}}

\title{Robust Rao's score tests for the correlation of the errors in
seemingly unrelated regressions}
\author{N. MART\'IN}\affil{Department of Statistics and Operations Research and Interdisciplinary Mathematics Institute,\\ Complutense University of Madrid, Plaza de Ciencias 3, 28040 Madrid, Spain \email{nimartin@ucm.es}}
\date{}
\begin{document}
\maketitle
\begin{abstract}
The Rao's \(\beta\)-score tests on correlation matrices, built from
restricted minimum density power divergence estimators, and their
correction over the elliptical family were obtained for independent and
identically distributed observations. We show that they apply without
change to the correlation matrix of the errors of a multivariate
regression model and of a seemingly unrelated regressions model. The
restricted estimator of the regression coefficients is a weighted least
squares estimator with one weight for each observation, the
test-statistics are the same expressions computed on the residuals of
the restricted fit, and, under regularity conditions which involve no
moments of the errors for \(\beta>0\), the asymptotic distribution of
the corrected test-statistic under the null hypothesis is chi-square for
every elliptical distribution of the errors and every bounded design,
because the estimating function of the regression coefficients is odd in
the error and that of the scatter matrix is even. For \(\beta=0\) and
the hypothesis of uncorrelatedness the test is the Lagrange multiplier
test of diagonality of Breusch and Pagan (1980). The tuning parameter is
chosen in closed form from the loss of efficiency under normality which
is tolerated, and a preliminary screening of the regressors protects the
tests against bad leverage points. In a simulation study the tests keep
the size with outlying responses, for which the test of Breusch and
Pagan and its heteroscedasticity robust version reject a true null
hypothesis in almost every sample, and they are more powerful than the
latter under heavy-tailed errors. Two data sets illustrate the tests.
\end{abstract}


\section{Introduction}\label{sec-intro}

The Rao's \(\beta\)-score tests on correlation matrices of Martín and
Almaraz (2026) are built from restricted minimum density power
divergence estimators under the multivariate normal model, and Martín
and Marín (2026) showed that, over the elliptical family, the
distribution of the test-statistic under the null hypothesis is a
chi-square distribution multiplied by a scalar \(\tau(\beta,g)\), which
can be estimated by cross moments of the standardized observations. Both
papers consider independent and identically distributed observations. In
applications the correlation matrix of interest is often that of the
errors of a regression model. The best known case is the Lagrange
multiplier test of Breusch and Pagan (1980) for the diagonality of the
variance-covariance matrix of the errors of the seemingly unrelated
regressions model of Zellner (1962), which decides whether the equations
may be estimated separately.

This paper shows that the tests and their correction carry over to the
regression setting. The test-statistics are those of Martín and Almaraz
(2026) computed on the residuals of the restricted fit, the restricted
estimator of the regression coefficients is a weighted least squares
estimator, and the asymptotic distribution under the null hypothesis,
the scalar \(\tau(\beta,g)\) and its estimator are those of Martín and
Marín (2026), for every bounded design. For \(\beta=0\) and
uncorrelatedness the test-statistic is the one of Breusch and Pagan
(1980), so the tests proposed here are robust versions of it which are
valid over the elliptical family and extend to a given correlation
matrix and to equicorrelation. A robust version of the test
of Breusch and Pagan for heteroscedasticity in linear regression, based
on Rao's \(\beta\)-score, was given by Martín (2026); the hypothesis
considered here is the diagonality of the covariance matrix of the
errors, which is the subject of Breusch and Pagan (1980). In the econometric literature the tests
of this hypothesis, reviewed by Moscone and Tosetti (2009), have been
made valid under non-normal and heteroscedastic errors (Halunga et al.,
2017), but they are not protected against outliers. A robust version of
the test of Breusch and Pagan (1980) for seemingly unrelated regressions
was proposed by Peremans and Van Aelst (2018), with weighted
correlations of the residuals of restricted MM-estimators; its
asymptotic distribution under the null hypothesis is a chi-square
distribution multiplied by a constant which depends on the distribution
of the errors, and the fast and robust bootstrap is used to approximate
it. The tests proposed here are Rao's score tests derived from a
divergence, so that the constants of the asymptotic theory, the
efficiency and the estimator of \(\tau(\beta,g)\) are available in
closed form, the restricted fit is a weighted least squares fit which
requires no preliminary high breakdown point estimator, and hypotheses
other than diagonality are covered. The restricted estimator is a
particular case of the minimum density power divergence estimator
studied by Canterle and Patriota (2027) for normal regression models
with general parameterization, where it is obtained by numerical
optimization and tests are not considered; the tests, their validity
under elliptical errors and the weighted least squares form of the
estimator are new.

\section{Model, restricted estimators and
test-statistics}\label{sec-model}

\subsection{Model}\label{sec-themodel}

Let \(\boldsymbol{Y}_{1},\ldots,\boldsymbol{Y}_{n}\) be independent
\(p\)-dimensional random vectors such that
\begin{equation}\protect\phantomsection\label{eq-model}{
\boldsymbol{Y}_{i}=\boldsymbol{B}_{0}^{\top}\boldsymbol{x}_{i}+\boldsymbol{\epsilon}_{i},\qquad i=1,\ldots,n,
}\end{equation} where
\(\boldsymbol{x}_{i}^{\top}=(1,x_{i1},\ldots,x_{iq})\) is the \(i\)-th
row of the fixed design matrix
\(\mathbb{X}_{n}=(\boldsymbol{x}_{1},\ldots,\boldsymbol{x}_{n})^{\top}\),
of order \(n\times(q+1)\), \(\boldsymbol{B}_{0}\) is the
\((q+1)\times p\) matrix of regression coefficients, and the errors
\(\boldsymbol{\epsilon}_{1},\ldots,\boldsymbol{\epsilon}_{n}\) are
independent and identically distributed with the elliptical density
\(\det^{-1/2}(\boldsymbol{\Sigma}_{0})\,g(\boldsymbol{\epsilon}^{\top}\boldsymbol{\Sigma}_{0}^{-1}\boldsymbol{\epsilon})\),
with
\(\boldsymbol{\Sigma}_{0}=\boldsymbol{\Lambda}_{0}^{1/2}\boldsymbol{R}_{0}\boldsymbol{\Lambda}_{0}^{1/2}\),
\(\boldsymbol{\Lambda}_{0}\) diagonal and \(\boldsymbol{R}_{0}\) the
correlation matrix of \(\boldsymbol{\Sigma}_{0}\). With
\(\mathbb{Y}_{n}=(\boldsymbol{Y}_{1},\ldots,\boldsymbol{Y}_{n})^{\top}\)
and
\(\boldsymbol{\mathcal{E}}_{n}=(\boldsymbol{\epsilon}_{1},\ldots,\boldsymbol{\epsilon}_{n})^{\top}\),
both of order \(n\times p\), the model is \[
\mathbb{Y}_{n}=\mathbb{X}_{n}\boldsymbol{B}_{0}+\boldsymbol{\mathcal{E}}_{n}.
\] For a matrix \(\boldsymbol{B}\) of order \((q+1)\times p\) the
residuals are
\(\boldsymbol{\epsilon}_{i}(\boldsymbol{B})=\boldsymbol{Y}_{i}-\boldsymbol{B}^{\top}\boldsymbol{x}_{i}\),
\(i=1,\ldots,n\), and
\(\boldsymbol{\mathcal{E}}_{n}(\boldsymbol{B})=\mathbb{Y}_{n}-\mathbb{X}_{n}\boldsymbol{B}\).
The working model is
\(\boldsymbol{Y}_{i}\sim\mathcal{N}_{p}(\boldsymbol{B}^{\top}\boldsymbol{x}_{i},\boldsymbol{\Sigma})\),
with density \(f_{i,\boldsymbol{\theta}}\), and the parameter vector is
\[
\boldsymbol{\theta}=(\operatorname{vec}^{\top}(\boldsymbol{B}),\operatorname{vech}^{\top}(\boldsymbol{\Sigma}))^{\top},
\] that is, the parameter vector of Martín and Almaraz (2026) with
\(\boldsymbol{\mu}\) replaced by \(\operatorname{vec}(\boldsymbol{B})\);
the model with \(q=0\) is the one considered there, with
\(\boldsymbol{B}^{\top}=\boldsymbol{\mu}\). As in that paper,
\(\boldsymbol{\Sigma}=\boldsymbol{\Lambda}^{1/2}\boldsymbol{R}\boldsymbol{\Lambda}^{1/2}\)
and the hypotheses are on \(\boldsymbol{R}\), a specified correlation
matrix \(\boldsymbol{R}_{0}\), in particular uncorrelatedness,
\(\boldsymbol{R}_{0}=\boldsymbol{I}_{p}\), and equicorrelation with an
unknown common correlation,
\(\boldsymbol{R}(\rho_{12})=(1-\rho_{12})\boldsymbol{I}_{p}+\rho_{12}\boldsymbol{1}_{p}\boldsymbol{1}_{p}^{\top}\).
Under an elliptical distribution which is not normal, uncorrelated errors are not independent, so the hypothesis \(\boldsymbol{R}_{0}=\boldsymbol{I}_{p}\) is uncorrelatedness and not independence of the equations; it is the condition under which generalized least squares coincides with least squares equation by equation.

\subsection{\texorpdfstring{The
\(\beta\)-score}{The \textbackslash beta-score}}\label{sec-score}

Let
\(w_{\beta}(\boldsymbol{\epsilon};\boldsymbol{\Sigma})=e^{-\frac{\beta}{2}\boldsymbol{\epsilon}^{\top}\boldsymbol{\Sigma}^{-1}\boldsymbol{\epsilon}}\).
Since
\(\int f_{i,\boldsymbol{\theta}}^{1+\beta}(\boldsymbol{y})d\boldsymbol{y}\)
does not depend on the location, the objective function of the minimum
density power divergence estimator for independent and non-identically
distributed observations (Ghosh and Basu, 2013) is, for \(\beta>0\),
\begin{equation}\protect\phantomsection\label{eq-Hn}{
H_{\beta,n}(\boldsymbol{B},\boldsymbol{\Sigma})=\frac{1}{(2\pi)^{\frac{\beta p}{2}}\det^{\frac{\beta}{2}}(\boldsymbol{\Sigma})}\left[(\beta+1)^{-\frac{p}{2}}-\left(1+\frac{1}{\beta}\right)\frac{1}{n}\sum_{i=1}^{n}w_{\beta}(\boldsymbol{\epsilon}_{i}(\boldsymbol{B});\boldsymbol{\Sigma})\right],
}\end{equation} and minus the average log-likelihood for \(\beta=0\),
which is the objective function of the independent and identically
distributed case with \(\boldsymbol{X}_{i}-\boldsymbol{\mu}\) replaced
by \(\boldsymbol{\epsilon}_{i}(\boldsymbol{B})\). Write \[
\boldsymbol{W}_{\beta}(\boldsymbol{\theta})=\operatorname{diag}\left(w_{\beta}(\boldsymbol{\epsilon}_{1}(\boldsymbol{B});\boldsymbol{\Sigma}),\ldots,w_{\beta}(\boldsymbol{\epsilon}_{n}(\boldsymbol{B});\boldsymbol{\Sigma})\right),
\qquad
\kappa_{0,n}(\boldsymbol{\theta})=\frac{1}{n}\boldsymbol{1}_{n}^{\top}\boldsymbol{W}_{\beta}(\boldsymbol{\theta})\boldsymbol{1}_{n}-\beta(\beta+1)^{-(\frac{p}{2}+1)},
\] and
\(a_{\beta}(\boldsymbol{\Sigma})=(2\pi)^{-\frac{\beta p}{2}}\det^{-\frac{\beta}{2}}(\boldsymbol{\Sigma})\).
The \(\beta\)-score is
\(\boldsymbol{U}_{\beta,n}(\boldsymbol{\theta})=\frac{1}{n}\sum_{i=1}^{n}\boldsymbol{u}_{\beta,i}(\boldsymbol{Y}_{i},\boldsymbol{\theta})\),
with
\(\boldsymbol{u}_{\beta,i}(\boldsymbol{y},\boldsymbol{\theta})=\boldsymbol{s}_{i,\boldsymbol{\theta}}(\boldsymbol{y})f_{i,\boldsymbol{\theta}}^{\beta}(\boldsymbol{y})-\boldsymbol{\xi}_{\beta}(\boldsymbol{\theta})\),
and
\(\partial H_{\beta,n}(\boldsymbol{B},\boldsymbol{\Sigma})/\partial\boldsymbol{\theta}=-(1+\beta)\boldsymbol{U}_{\beta,n}(\boldsymbol{\theta})\).
The components of the score are
\(\boldsymbol{s}_{i,\operatorname{vec}(\boldsymbol{B})}(\boldsymbol{y})=(\boldsymbol{\Sigma}^{-1}\boldsymbol{\epsilon}_{i}(\boldsymbol{B}))\otimes\boldsymbol{x}_{i}\)
and
\(\boldsymbol{s}_{i,\operatorname{vech}(\boldsymbol{\Sigma})}(\boldsymbol{y})=\frac{1}{2}\boldsymbol{G}_{p}^{\top}(\boldsymbol{\Sigma}^{-1}\otimes\boldsymbol{\Sigma}^{-1})\operatorname{vec}(\boldsymbol{\epsilon}_{i}(\boldsymbol{B})\boldsymbol{\epsilon}_{i}^{\top}(\boldsymbol{B})-\boldsymbol{\Sigma})\),
the component of \(\boldsymbol{\xi}_{\beta}(\boldsymbol{\theta})\) for
\(\operatorname{vec}(\boldsymbol{B})\) is zero and the one for
\(\operatorname{vech}(\boldsymbol{\Sigma})\) is
\(-\frac{\beta}{2}(\beta+1)^{-(\frac{p}{2}+1)}a_{\beta}(\boldsymbol{\Sigma})\boldsymbol{G}_{p}^{\top}\operatorname{vec}(\boldsymbol{\Sigma}^{-1})\).
Hence the two components of the \(\beta\)-score are, in matrix form,
\begin{equation}\protect\phantomsection\label{eq-UB}{
\boldsymbol{U}_{\beta,n}^{\boldsymbol{B}}(\boldsymbol{\theta})=\frac{a_{\beta}(\boldsymbol{\Sigma})}{n}\operatorname{vec}\left(\mathbb{X}_{n}^{\top}\boldsymbol{W}_{\beta}(\boldsymbol{\theta})\boldsymbol{\mathcal{E}}_{n}(\boldsymbol{B})\boldsymbol{\Sigma}^{-1}\right),
}\end{equation} \begin{equation}\protect\phantomsection\label{eq-US}{
\boldsymbol{U}_{\beta,n}^{\boldsymbol{\Sigma}}(\boldsymbol{\theta})=\frac{a_{\beta}(\boldsymbol{\Sigma})}{2}\boldsymbol{G}_{p}^{\top}(\boldsymbol{\Sigma}^{-1}\otimes\boldsymbol{\Sigma}^{-1})\operatorname{vec}\left(\frac{1}{n}\boldsymbol{\mathcal{E}}_{n}^{\top}(\boldsymbol{B})\boldsymbol{W}_{\beta}(\boldsymbol{\theta})\boldsymbol{\mathcal{E}}_{n}(\boldsymbol{B})-\kappa_{0,n}(\boldsymbol{\theta})\boldsymbol{\Sigma}\right).
}\end{equation} The design matrix enters (\ref{eq-US}) only through the
matrix of residuals.

\subsection{Restricted estimators}\label{sec-estimators}

\begin{proposition}[]\protect\hypertarget{prp-estimators}{}\label{prp-estimators}

Let \(\beta\geq0\) and consider a hypothesis on \(\boldsymbol{R}\) of
Martín and Almaraz (2026). Let
\(\widetilde{\boldsymbol{\theta}}_{\beta}=(\operatorname{vec}^{\top}(\widetilde{\boldsymbol{B}}_{\beta}),\operatorname{vech}^{\top}(\widetilde{\boldsymbol{\Sigma}}_{\beta}))^{\top}\)
be the restricted minimum density power divergence estimator, with
\(\widetilde{\boldsymbol{\Sigma}}_{\beta}=\widetilde{\boldsymbol{\Lambda}}_{\beta}^{1/2}\widetilde{\boldsymbol{R}}_{\beta}\widetilde{\boldsymbol{\Lambda}}_{\beta}^{1/2}\)
and \(\widetilde{\boldsymbol{R}}_{\beta}=\boldsymbol{R}_{0}\) or
\(\widetilde{\boldsymbol{R}}_{\beta}=\boldsymbol{R}(\widetilde{\rho}_{12,\beta})\),
and let
\(\widetilde{\boldsymbol{W}}_{\beta}=\boldsymbol{W}_{\beta}(\widetilde{\boldsymbol{\theta}}_{\beta})\)
and
\(\widetilde{\boldsymbol{\mathcal{E}}}_{n,\beta}=\boldsymbol{\mathcal{E}}_{n}(\widetilde{\boldsymbol{B}}_{\beta})\).
Then \begin{equation}\protect\phantomsection\label{eq-Btilde}{
\widetilde{\boldsymbol{B}}_{\beta}=\left(\mathbb{X}_{n}^{\top}\widetilde{\boldsymbol{W}}_{\beta}\mathbb{X}_{n}\right)^{-1}\mathbb{X}_{n}^{\top}\widetilde{\boldsymbol{W}}_{\beta}\mathbb{Y}_{n},
}\end{equation} and \(\widetilde{\boldsymbol{\Lambda}}_{\beta}\), and
\(\widetilde{\rho}_{12,\beta}\) when the common correlation is unknown,
satisfy the estimating equations of Martín and Almaraz (2026) with
\begin{equation}\protect\phantomsection\label{eq-Stilde}{
\begin{gathered}\widetilde{\kappa}_{0}(p,\beta)=\frac{1}{n}\boldsymbol{1}_{n}^{\top}\widetilde{\boldsymbol{W}}_{\beta}\boldsymbol{1}_{n}-\beta(\beta+1)^{-(\frac{p}{2}+1)},\\
\widetilde{\boldsymbol{S}}_{\boldsymbol{\epsilon},\beta}=\frac{\frac{1}{n}\widetilde{\boldsymbol{\mathcal{E}}}_{n,\beta}^{\top}\widetilde{\boldsymbol{W}}_{\beta}\widetilde{\boldsymbol{\mathcal{E}}}_{n,\beta}}{\widetilde{\kappa}_{0}(p,\beta)},
\qquad
\widetilde{\boldsymbol{R}}_{\boldsymbol{\epsilon},\beta}=\widetilde{\boldsymbol{\Lambda}}_{\beta}^{-1/2}\widetilde{\boldsymbol{S}}_{\boldsymbol{\epsilon},\beta}\widetilde{\boldsymbol{\Lambda}}_{\beta}^{-1/2},\end{gathered}
}\end{equation} in the place of
\(\widetilde{\boldsymbol{S}}_{\boldsymbol{X},\beta}\) and
\(\widetilde{\boldsymbol{R}}_{\boldsymbol{X},\beta}\).

\end{proposition}

Proof. By (\ref{eq-UB}),
\(\boldsymbol{U}_{\beta,n}^{\boldsymbol{B}}(\boldsymbol{\theta})=\boldsymbol{0}\)
is equivalent to
\(\mathbb{X}_{n}^{\top}\boldsymbol{W}_{\beta}(\boldsymbol{\theta})(\mathbb{Y}_{n}-\mathbb{X}_{n}\boldsymbol{B})=\boldsymbol{0}_{(q+1)\times p}\),
because \(\boldsymbol{\Sigma}\) is nonsingular, and this is
(\ref{eq-Btilde}). As a function of \(\boldsymbol{\Sigma}\) for a given
matrix of residuals, (\ref{eq-Hn}) is the objective function of Martín
and Almaraz (2026), so the estimating equations of the variances and of
the common correlation are theirs, with the weighted matrix of sums of
squares and products of the residuals in the place of that of the
centred observations.

The estimator (\ref{eq-Btilde}) is a weighted least squares estimator
with the same weight for the \(p\) components of an observation, and
\(\widetilde{\boldsymbol{\Sigma}}_{\beta}\) enters it only through the
weights. For \(\beta=0\) the weights are equal to one and
\(\widetilde{\boldsymbol{B}}_{0}\) is the least squares estimator.

\subsection{Test-statistics}\label{sec-statistics}

With \(\kappa_{1}(p,\beta)=2(2\beta+1)^{-\frac{p}{2}-2}\), the Rao's
\(\beta\)-score test-statistic is
\begin{equation}\protect\phantomsection\label{eq-R}{
\widetilde{R}_{\beta,n}=n\,\widetilde{\kappa}_{0}^{2}(p,\beta)\,\kappa_{1}^{-1}(p,\beta)\operatorname{trace}\left(\left(\widetilde{\boldsymbol{R}}_{\beta}^{-1}\widetilde{\boldsymbol{R}}_{\boldsymbol{\epsilon},\beta}-\boldsymbol{I}_{p}\right)^{2}\right),
}\end{equation} with \(r=p(p-1)/2\) degrees of freedom for a specified
\(\boldsymbol{R}_{0}\) and \(r=(p+1)(p-2)/2\) for equicorrelation with
an unknown common correlation; for uncorrelatedness,
\(\widetilde{R}_{\beta,n}=2n\,\widetilde{\kappa}_{0}^{2}(p,\beta)\kappa_{1}^{-1}(p,\beta)\sum_{j<k}R_{jk,\beta}^{2}\),
where \(R_{jk,\beta}\) are the off-diagonal elements of
\(\widetilde{\boldsymbol{R}}_{\boldsymbol{\epsilon},\beta}\). Let
\(\widetilde{\boldsymbol{\epsilon}}_{i,\beta}=\boldsymbol{\epsilon}_{i}(\widetilde{\boldsymbol{B}}_{\beta})\),
\(\widetilde{\boldsymbol{Z}}_{i}=\widetilde{\boldsymbol{\Sigma}}_{\beta}^{-1/2}\widetilde{\boldsymbol{\epsilon}}_{i,\beta}\),
\(\widetilde{t}_{i}=\widetilde{\boldsymbol{Z}}_{i}^{\top}\widetilde{\boldsymbol{Z}}_{i}\)
and \(\widetilde{w}_{i}=e^{-\frac{\beta}{2}\widetilde{t}_{i}}\),
\(i=1,\ldots,n\), so that
\(\widetilde{\boldsymbol{W}}_{\beta}=\operatorname{diag}(\widetilde{w}_{1},\ldots,\widetilde{w}_{n})\).
The corrected test-statistic of Martín and Marín (2026) is
\begin{equation}\protect\phantomsection\label{eq-Rstar}{
\widetilde{R}_{\beta,n}^{\ast}=\frac{\widetilde{R}_{\beta,n}}{\widehat{\tau}},
\qquad
\widehat{\tau}=\frac{(1+2\beta)^{\frac{p}{2}+2}}{np(p-1)}\sum_{i=1}^{n}\sum_{j\neq k}\widetilde{w}_{i}^{2}\widetilde{Z}_{ij}^{2}\widetilde{Z}_{ik}^{2}.
}\end{equation}

\begin{proposition}[]\protect\hypertarget{prp-rao}{}\label{prp-rao}

For the normal working model, every \(\beta\geq0\) and every design
matrix, the matrices
\(\bar{\boldsymbol{J}}_{\beta,n}(\boldsymbol{\theta})=\frac{1}{n}\sum_{i=1}^{n}\operatorname{E}_{\boldsymbol{\theta}}[\boldsymbol{s}_{i,\boldsymbol{\theta}}(\boldsymbol{Y}_{i})\boldsymbol{s}_{i,\boldsymbol{\theta}}^{\top}(\boldsymbol{Y}_{i})f_{i,\boldsymbol{\theta}}^{\beta}(\boldsymbol{Y}_{i})]\)
and
\(\bar{\boldsymbol{K}}_{\beta,n}(\boldsymbol{\theta})=\frac{1}{n}\sum_{i=1}^{n}\operatorname{Var}_{\boldsymbol{\theta}}[\boldsymbol{u}_{\beta,i}(\boldsymbol{Y}_{i},\boldsymbol{\theta})]\)
are block diagonal with respect to
\((\operatorname{vec}(\boldsymbol{B}),\operatorname{vech}(\boldsymbol{\Sigma}))\),
and their blocks for \(\operatorname{vech}(\boldsymbol{\Sigma})\) are
those of the independent and identically distributed normal model.
Consequently the Rao's \(\beta\)-score test-statistic of the regression
model for a hypothesis on \(\boldsymbol{R}\) is (\ref{eq-R}).

\end{proposition}

Proof. Under \(f_{i,\boldsymbol{\theta}}\) the residual
\(\boldsymbol{\epsilon}_{i}(\boldsymbol{B})\) is
\(\mathcal{N}_{p}(\boldsymbol{0}_{p},\boldsymbol{\Sigma})\), hence
symmetric about the origin. The component
\(\boldsymbol{s}_{i,\operatorname{vec}(\boldsymbol{B})}\) is an odd
function of \(\boldsymbol{\epsilon}_{i}(\boldsymbol{B})\), and
\(\boldsymbol{s}_{i,\operatorname{vech}(\boldsymbol{\Sigma})}\) and
\(f_{i,\boldsymbol{\theta}}^{\beta}\) are even functions of it. The
elements of the blocks which link \(\operatorname{vec}(\boldsymbol{B})\)
and \(\operatorname{vech}(\boldsymbol{\Sigma})\) are therefore
expectations of odd functions of
\(\boldsymbol{\epsilon}_{i}(\boldsymbol{B})\), which are zero. The
blocks for \(\operatorname{vech}(\boldsymbol{\Sigma})\) are expectations
of even functions of \(\boldsymbol{\epsilon}_{i}(\boldsymbol{B})\),
whose distribution does not depend on \(i\) or on
\(\boldsymbol{x}_{i}\). The Rao's \(\beta\)-score test-statistic (Basu
et al., 2022) is a quadratic form in
\(\boldsymbol{U}_{\beta,n}(\widetilde{\boldsymbol{\theta}}_{\beta})\)
whose matrix is computed from
\(\bar{\boldsymbol{J}}_{\beta,n}(\widetilde{\boldsymbol{\theta}}_{\beta})\),
\(\bar{\boldsymbol{K}}_{\beta,n}(\widetilde{\boldsymbol{\theta}}_{\beta})\)
and the matrix of derivatives of the restrictions, whose rows for
\(\operatorname{vec}(\boldsymbol{B})\) are zero. With block diagonal
matrices only
\(\boldsymbol{U}_{\beta,n}^{\boldsymbol{\Sigma}}(\widetilde{\boldsymbol{\theta}}_{\beta})\)
and the blocks for \(\operatorname{vech}(\boldsymbol{\Sigma})\) enter
it, and by (\ref{eq-US}) these are the quantities of Martín and Almaraz
(2026) computed on \(\widetilde{\boldsymbol{\mathcal{E}}}_{n,\beta}\).

\section{Asymptotic distribution under elliptical
errors}\label{sec-asymptotic}

Let \(c_{\beta}(g)\), \(\tau(\beta,g)\) and \(a_{J}(\beta,g)\) be as in
Martín and Marín (2026),
\(\boldsymbol{\Sigma}_{\beta}(g)=c_{\beta}(g)\boldsymbol{\Sigma}_{0}\)
and
\(\boldsymbol{\theta}_{\beta}(g)=(\operatorname{vec}^{\top}(\boldsymbol{B}_{0}),\operatorname{vech}^{\top}(\boldsymbol{\Sigma}_{\beta}(g)))^{\top}\).
The following conditions are assumed.

\textbf{(A1)} The errors
\(\boldsymbol{\epsilon}_{1},\ldots,\boldsymbol{\epsilon}_{n}\) are
independent and identically distributed with the elliptical distribution
of Section~\ref{sec-themodel}, the minimizer of the functional of Martín
and Marín (2026) at this distribution is unique, \(\lambda\neq0\) and
\(\boldsymbol{M}_{\boldsymbol{\Sigma}}^{\top}\boldsymbol{J}_{g}^{\boldsymbol{\Sigma}}\boldsymbol{M}_{\boldsymbol{\Sigma}}\)
is nonsingular, where the scalar \(\lambda\) and the matrices
\(\boldsymbol{M}_{\boldsymbol{\Sigma}}\) and
\(\boldsymbol{J}_{g}^{\boldsymbol{\Sigma}}\) are defined in the
Appendix.

\textbf{(A2)} The design is bounded,
\(\sup_{i\geq1}\Vert\boldsymbol{x}_{i}\Vert<\infty\), and
\(\frac{1}{n}\mathbb{X}_{n}^{\top}\mathbb{X}_{n}\underset{n\rightarrow\infty}{\longrightarrow}\boldsymbol{Q}\),
a positive definite matrix.

\textbf{(A3)} The restricted estimator is consistent,
\(\widetilde{\boldsymbol{\theta}}_{\beta}\underset{n\rightarrow\infty}{\overset{P}{\longrightarrow}}\boldsymbol{\theta}_{\beta}(g)\).

For \(\beta>0\) the estimating functions and their derivatives are
bounded, so that no moment of the errors is required, and
\(\boldsymbol{\Sigma}_{0}\) is a scatter matrix. When the errors have
finite second moments it is proportional to their variance-covariance
matrix and \(\boldsymbol{R}_{0}\) is their correlation matrix;
otherwise, as for the multivariate \(t\) distribution with one or two
degrees of freedom, the hypotheses refer to the correlation matrix
\(\boldsymbol{R}_{0}\) of the scatter matrix. The two last conditions of
(A1) are conditions on \(g\). With
\(t=\boldsymbol{\epsilon}_{1}^{\top}\boldsymbol{\Sigma}_{\beta}^{-1}(g)\boldsymbol{\epsilon}_{1}\)
and \(A_{k}=\operatorname{E}[e^{-\frac{\beta}{2}t}t^{k}]\), \(k=0,1,2\),
as in Martín and Marín (2026), \(\lambda\) is a positive multiple of
\((1-\beta)A_{0}+\beta^{2}(\beta+1)^{-(\frac{p}{2}+1)}\), which is
positive for \(\beta\leq1\), and for the hypothesis of uncorrelatedness
\(\boldsymbol{M}_{\boldsymbol{\Sigma}}^{\top}\boldsymbol{J}_{g}^{\boldsymbol{\Sigma}}\boldsymbol{M}_{\boldsymbol{\Sigma}}\)
is nonsingular if and only if
\begin{equation}\protect\phantomsection\label{eq-scalarconditions}{
(p+2)A_{1}-\beta A_{2}\neq0\qquad\text{and}\qquad(2+\beta p)A_{1}-\beta A_{2}\neq0,
}\end{equation} the first condition being \(a_{J}(\beta,g)\neq0\). Both
quantities are positive under normality, for which they are
\(p(p+2)(\beta+1)^{-(\frac{p}{2}+2)}\) and
\(p(2+\beta^{2}p)(\beta+1)^{-(\frac{p}{2}+2)}\), and numerically they
are also positive for the multivariate \(t\) distributions with \(1\),
\(2\), \(3\) and \(5\) degrees of freedom, \(p=2,3,5,10\) and \(\beta\)
between \(0.05\) and \(1\).

Condition (A3) is satisfied by a sequence of solutions of the estimating
equations of the restricted estimator, as the next result shows.

\begin{proposition}[]\protect\hypertarget{prp-root}{}\label{prp-root}

Let \(\beta>0\), assume (A1) and (A2), and let the null hypothesis hold.
Then, for every \(\varepsilon>0\) there exist \(K>0\) and
\(n_{0}\in\mathbb{N}\) such that, for every \(n\geq n_{0}\), with
probability at least \(1-\varepsilon\) the estimating equations of the
restricted estimator have a solution
\(\widetilde{\boldsymbol{\theta}}_{\beta}\) with
\(\sqrt{n}\,\Vert\widetilde{\boldsymbol{\theta}}_{\beta}-\boldsymbol{\theta}_{\beta}(g)\Vert\leq K\).
If, for each \(n\), \(\widetilde{\boldsymbol{\theta}}_{\beta}\) denotes
a solution with the smallest value of
\(\Vert\widetilde{\boldsymbol{\theta}}_{\beta}-\boldsymbol{\theta}_{\beta}(g)\Vert\),
then
\(\sqrt{n}(\widetilde{\boldsymbol{\theta}}_{\beta}-\boldsymbol{\theta}_{\beta}(g))\)
is bounded in probability and (A3) holds.

\end{proposition}

Since the weights are not monotone functions of the residuals, the
estimating equations can have more than one solution, and Proposition
\ref{prp-root}, and hence the results which follow, refer to the
solution which is closest to \(\boldsymbol{\theta}_{\beta}(g)\).
The restricted estimator is a solution of the estimating equations and not a global minimizer of (\ref{eq-Hn}): in model (\ref{eq-model}), when \((q+1)/n>\beta(\beta+1)^{-(\frac{p}{2}+1)}\), (\ref{eq-Hn}) tends to \(-\infty\) if \(q+1\) observations are fitted exactly and \(\boldsymbol{\Sigma}\) tends to the zero matrix, as happens with the likelihood of the multivariate \(t\) regression model with unknown degrees of freedom (Fernández and Steel, 1999).

\begin{theorem}[]\protect\hypertarget{thm-reg}{}\label{thm-reg}

Let \(\beta>0\), assume (A1), (A2) and (A3), and consider a hypothesis
on \(\boldsymbol{R}\) of Martín and Almaraz (2026), with \(r\) degrees
of freedom. Let \(\widetilde{R}_{\beta,n}^{\,0}\) be the test-statistic
of Martín and Marín (2026) computed from the unobservable errors
\(\boldsymbol{\epsilon}_{1},\ldots,\boldsymbol{\epsilon}_{n}\) as an
independent and identically distributed sample with unknown location.
Then, under the null hypothesis,
\begin{equation}\protect\phantomsection\label{eq-limit}{
\widetilde{R}_{\beta,n}-\widetilde{R}_{\beta,n}^{\,0}\underset{n\rightarrow\infty}{\overset{P}{\longrightarrow}}0,
\qquad
\widetilde{R}_{\beta,n}\underset{n\rightarrow\infty}{\overset{\mathcal{L}}{\longrightarrow}}\tau(\beta,g)\,\chi_{r}^{2},
}\end{equation} the estimator \(\widehat{\tau}\) in (\ref{eq-Rstar}) is
consistent for \(\tau(\beta,g)\), and
\begin{equation}\protect\phantomsection\label{eq-limitstar}{
\widetilde{R}_{\beta,n}^{\ast}\underset{n\rightarrow\infty}{\overset{\mathcal{L}}{\longrightarrow}}\chi_{r}^{2}.
}\end{equation} In particular the asymptotic distribution of
\(\widetilde{R}_{\beta,n}^{\ast}\) under the null hypothesis does not
depend on the design matrix, on \(\boldsymbol{B}_{0}\) or on \(g\).

\end{theorem}

\begin{corollary}[]\protect\hypertarget{cor-regnormal}{}\label{cor-regnormal}

Under the conditions of Theorem~\ref{thm-reg} and normal errors,
\(\tau(\beta,\phi)=1\) and \(\widetilde{R}_{\beta,n}\) converges in
distribution, as \(n\rightarrow\infty\), to the chi-square distribution
with \(r\) degrees of freedom, without correction.

\end{corollary}

\begin{refremark}
For \(\beta=0\) the restricted estimator is the restricted maximum
likelihood estimator and, with finite fourth moments, the classical
arguments give (\ref{eq-limit}) and (\ref{eq-limitstar}) with
\(\tau(0,g)=1+\kappa\), \(\kappa\) being the kurtosis parameter of the
elliptical family. For uncorrelatedness,
\(\widetilde{\kappa}_{0}^{2}(p,0)\kappa_{1}^{-1}(p,0)=1/2\) and
\(\widetilde{R}_{0,n}=n\sum_{j<k}r_{jk}^{2}\), with \(r_{jk}\) the
sample correlations of the least squares residuals, which is the
Lagrange multiplier test-statistic of Breusch and Pagan (1980).

\label{rem-bp}

\end{refremark}

\begin{refremark}
In the seemingly unrelated regressions model each component has its own
regressors,
\(Y_{ij}=\boldsymbol{x}_{ij}^{\top}\boldsymbol{\beta}_{j}+\epsilon_{ij}\),
with design matrix
\(\mathbb{X}_{n,j}=(\boldsymbol{x}_{1j},\ldots,\boldsymbol{x}_{nj})^{\top}\)
for the \(j\)-th equation, \(j=1,\ldots,p\). The component of the score
for \(\boldsymbol{\beta}_{j}\) is \(\boldsymbol{x}_{ij}\) times the
\(j\)-th element of
\(\boldsymbol{\Sigma}^{-1}\boldsymbol{\epsilon}_{i}\), which is odd in
the error, so Proposition~\ref{prp-rao} and Theorem~\ref{thm-reg} hold
with the same proof when (A2) holds for each \(\mathbb{X}_{n,j}\). The
estimating equations of
\(\boldsymbol{\beta}_{1},\ldots,\boldsymbol{\beta}_{p}\) are those of
weighted generalized least squares with the weights
\(\widetilde{w}_{i}\), and under uncorrelatedness they separate into \[
\widetilde{\boldsymbol{\beta}}_{j,\beta}=\left(\mathbb{X}_{n,j}^{\top}\widetilde{\boldsymbol{W}}_{\beta}\mathbb{X}_{n,j}\right)^{-1}\mathbb{X}_{n,j}^{\top}\widetilde{\boldsymbol{W}}_{\beta}\boldsymbol{Y}_{(j)},\qquad j=1,\ldots,p,
\] where \(\boldsymbol{Y}_{(j)}\) is the \(j\)-th column of
\(\mathbb{Y}_{n}\), with the same matrix of weights in the \(p\)
equations.

\label{rem-sur}

\end{refremark}

\begin{refremark}
The weights \(\widetilde{w}_{i}\) depend on the \(i\)-th observation
only through its residual. An outlying response is downweighted, whereas
a high-leverage point, an observation with a large diagonal element
\(h_{ii}\) of the Hat matrix
\(\boldsymbol{H}_{n}=\mathbb{X}_{n}(\mathbb{X}_{n}^{\top}\mathbb{X}_{n})^{-1}\mathbb{X}_{n}^{\top}\),
is not, unless its residual at the restricted fit is large. A bad
leverage point, which does not follow the model, attracts the fit and
may have a small residual, so that with bad leverage points the
estimating equations may have several roots, and the one reached by the
iteration depends on the starting value (Section~\ref{sec-sim}). A
preliminary screening of the regressors gives protection against them.
Since \begin{equation}\protect\phantomsection\label{eq-hat}{
h_{ii}=\frac{1}{n}+\frac{d_{0,i}^{2}}{n-1},
}\end{equation} where \(d_{0,i}^{2}\) is the squared Mahalanobis
distance of the regressors of the \(i\)-th observation, the constant
excluded, with respect to their sample mean vector and sample
variance-covariance matrix, the high-leverage points are the
observations with a large distance. Several leverage points can mask
each other in \(d_{0,i}^{2}\), so we use the squared robust distance
\(d_{i}^{2}\), computed with the minimum covariance determinant
estimators of location and scatter (Rousseeuw, 1984), and the
observations with \(d_{i}^{2}>\chi_{q,0.975}^{2}\) are discarded. The
screening depends on the design matrix only, so the errors of the
retained observations are still independent and identically distributed,
and Theorem \ref{thm-reg} and Corollary \ref{cor-regnormal} apply to
them, with \(n\) replaced by their number, provided that (A2) holds for
them. It does not distinguish the bad leverage points from the good
ones, which follow the model, and discarding the latter is its cost.
With or without the screening, a single weight is attached to each
observation, so that the protection is against outlying observations,
and not against the contamination which affects the components of an
observation independently (Alqallaf et al., 2009).

\label{rem-leverage}

\end{refremark}

\subsection{Choice of the tuning parameter}\label{sec-choice}

Under normality the asymptotic relative efficiency of the Rao's
\(\beta\)-score test with respect to the classical Rao's score test is
(Martín and Almaraz, 2026; Martín and Marín, 2026)
\begin{equation}\protect\phantomsection\label{eq-are}{
\mathrm{ARE}(\beta,p)=\frac{(1+2\beta)^{\frac{p}{2}+2}}{(1+\beta)^{p+4}}=\left\{1-\left(\frac{\beta}{1+\beta}\right)^{2}\right\}^{\frac{p}{2}+2},
}\end{equation} and by Theorem \ref{thm-reg} the test-statistic computed
on the residuals of the restricted fit is asymptotically equivalent to
the one computed on the errors, so that (\ref{eq-are}) holds in the
regression setting, whatever the design. The second expression in
(\ref{eq-are}) shows that the efficiency is strictly decreasing in
\(\beta\) and, for \(\beta>0\), in \(p\), and that for every
\(\delta\in(0,1)\) the equation \(\mathrm{ARE}(\beta,p)=1-\delta\) has
the unique solution
\begin{equation}\protect\phantomsection\label{eq-betadelta}{
\beta_{\delta}(p)=\frac{u_{\delta}(p)}{1-u_{\delta}(p)},\qquad u_{\delta}(p)=\left\{1-(1-\delta)^{\frac{2}{p+4}}\right\}^{1/2},
}\end{equation} with \(\mathrm{ARE}(\beta,p)\geq1-\delta\) if and only
if \(\beta\leq\beta_{\delta}(p)\). We propose to fix the loss of
efficiency under normality that is tolerated, \(\delta\), and to take
the tuning parameter which, among those which attain the efficiency
\(1-\delta\), minimizes the gross error sensitivity of the test; it is
given in (\ref{eq-betastar}) below and, except for large \(p\), it is
\(\beta_{\delta}(p)\), the largest tuning parameter which attains the
efficiency \(1-\delta\). To fix a target efficiency and to select the
tuning parameter by a robustness criterion among the values which attain
it is the principle followed by Hong et al.~(2026) for the exponential
squared loss in regression with spherical responses.

\begin{longtable}[]{@{}cccc@{}}
\caption{Tuning parameter \(\beta_{\delta}(p)\) which attains the
asymptotic relative efficiency \(1-\delta\) under
normality.}\label{tbl-betadelta}\tabularnewline
\toprule\noalign{}
\(p\) & \(\delta=0.05\) & \(\delta=0.10\) & \(\delta=0.20\) \\
\midrule\noalign{}
\endfirsthead
\toprule\noalign{}
\(p\) & \(\delta=0.05\) & \(\delta=0.10\) & \(\delta=0.20\) \\
\midrule\noalign{}
\endhead
\bottomrule\noalign{}
\endlastfoot
2 & 0.150 & 0.228 & 0.366 \\
3 & 0.137 & 0.208 & 0.331 \\
5 & 0.119 & 0.179 & 0.282 \\
10 & 0.093 & 0.139 & 0.215 \\
20 & 0.070 & 0.103 & 0.157 \\
\end{longtable}

The values of Table~\ref{tbl-betadelta} decrease with the dimension, so
that a fixed \(\beta\) becomes less efficient as \(p\) grows. For
\(p=3\) the values \(\beta=0.1\), \(0.2\) and \(0.3\) of
Section~\ref{sec-sim} have efficiencies \(0.971\), \(0.906\) and
\(0.826\). Under an elliptical distribution different from the normal
one the efficiency depends on \(g\) through \(\sigma_{1}(\beta,g)\)
(Martín and Marín, 2026), and (\ref{eq-betadelta}) is calibrated at the
normal distribution.

\begin{figure}[!htb]

\centering{

\includegraphics[width=0.75\linewidth,height=\textheight,keepaspectratio]{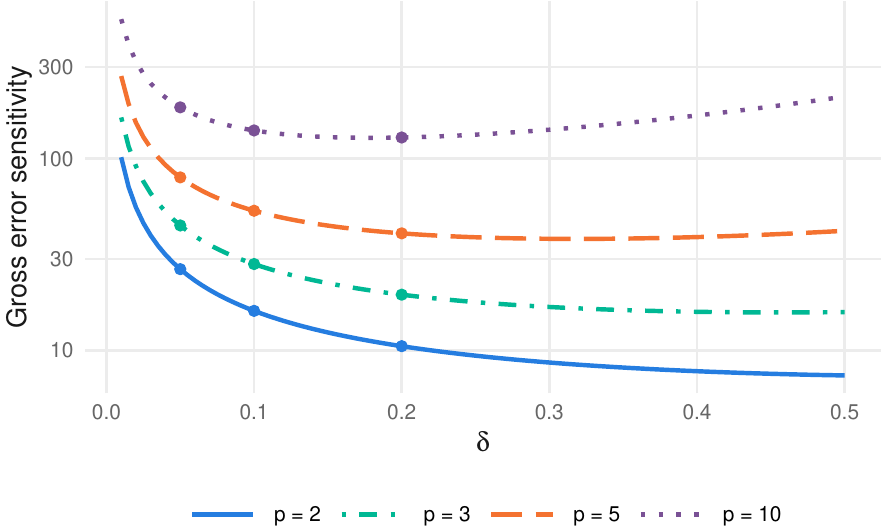}

}

\caption{\label{fig-tradeoff}Gross error sensitivity
\(\gamma^{\ast}(\beta_{\delta}(p),p)\) of the Rao's \(\beta\)-score test
of uncorrelatedness, in logarithmic scale, as a function of the loss of
efficiency \(\delta\) under normality. The points correspond to
\(\delta=0.05\), \(0.10\) and \(0.20\).}

\end{figure}

The robustness which is obtained in exchange for the loss of efficiency
\(\delta\) can be measured by the influence function of the test. Let
the errors have the distribution
\((1-\varepsilon)\mathcal{N}_{p}(\boldsymbol{0}_{p},\boldsymbol{\Sigma}_{0})+\varepsilon\,\delta_{\boldsymbol{\Lambda}_{0}^{1/2}\boldsymbol{z}}\),
with \(\boldsymbol{\Sigma}_{0}=\boldsymbol{\Lambda}_{0}\) and
\(\delta_{\boldsymbol{a}}\) the distribution degenerate at
\(\boldsymbol{a}\), and let \(T_{\beta}\) be the functional associated
with \(\widetilde{R}_{\beta,n}/n\) for the hypothesis of
uncorrelatedness. Since the off-diagonal elements of the functional of
\(\widetilde{\boldsymbol{R}}_{\boldsymbol{\epsilon},\beta}\) are zero at
\(\varepsilon=0\) and their derivatives with respect to \(\varepsilon\)
at \(\varepsilon=0\) are
\(\kappa_{0}^{-1}(p,\beta)e^{-\frac{\beta}{2}\boldsymbol{z}^{\top}\boldsymbol{z}}z_{j}z_{k}\),
with \(\kappa_{0}(p,\beta)=(\beta+1)^{-(\frac{p}{2}+1)}\), the
first-order influence function of \(T_{\beta}\) is zero and the
second-order one is
\begin{equation}\protect\phantomsection\label{eq-if2}{
\mathcal{IF}^{(2)}(\boldsymbol{z},T_{\beta})=2(2\beta+1)^{\frac{p}{2}+2}e^{-\beta\boldsymbol{z}^{\top}\boldsymbol{z}}\sum_{j<k}z_{j}^{2}z_{k}^{2},
}\end{equation} which does not depend on the design matrix. It is
bounded for every \(\beta>0\) and unbounded for \(\beta=0\), and its
supremum, attained when \(z_{j}^{2}=2/(p\beta)\), \(j=1,\ldots,p\), is
the gross error sensitivity
\begin{equation}\protect\phantomsection\label{eq-ges}{
\gamma^{\ast}(\beta,p)=\sup_{\boldsymbol{z}\in\mathbb{R}^{p}}\mathcal{IF}^{(2)}(\boldsymbol{z},T_{\beta})=\frac{4(p-1)}{pe^{2}}\frac{(2\beta+1)^{\frac{p}{2}+2}}{\beta^{2}}.
}\end{equation} As a function of \(\beta\), \(\gamma^{\ast}(\beta,p)\)
is decreasing in \((0,2/p)\) and increasing in \((2/p,\infty)\).
Therefore, among the values of the tuning parameter which attain the
efficiency \(1-\delta\), the gross error sensitivity is minimized by
\begin{equation}\protect\phantomsection\label{eq-betastar}{
\beta_{\delta}^{\ast}(p)=\min\left\{\beta_{\delta}(p),\frac{2}{p}\right\},
}\end{equation} and \(\beta_{\delta}^{\ast}(p)=\beta_{\delta}(p)\) for
\(p<39\) when \(\delta=0.05\), for \(p<19\) when \(\delta=0.10\) and for
\(p<9\) when \(\delta=0.20\); in Table~\ref{tbl-betadelta} the bound
\(2/p\) is active for \(p=10\) and \(\delta=0.20\) and for \(p=20\) and
\(\delta=0.10\) or \(0.20\). Figure~\ref{fig-tradeoff} shows
\(\gamma^{\ast}(\beta_{\delta}(p),p)\) as a function of \(\delta\). For
\(p=3\) the gross error sensitivity is \(44.8\), \(28.2\) and \(19.5\)
for \(\delta=0.05\), \(0.10\) and \(0.20\), and its minimum, \(15.8\),
is attained with a loss of efficiency of \(0.457\), so that most of the
robustness which can be reached is obtained with a moderate loss of
efficiency.

\needspace{22\baselineskip}

\section{Numerical results}\label{sec-numerical}

The test of uncorrelatedness with its correction, the choice of the
tuning parameter, the screening of the regressors and the diagnostics of
this section are implemented in the R package \texttt{betascoreSUR},
available at \url{https://github.com/NMA-NMA-NMA/betascoreSUR}.

\subsection{Simulation}\label{sec-sim}

We consider model (\ref{eq-model}) with \(p=3\),
\(\boldsymbol{x}_{i}^{\top}=(1,x_{i1},x_{i2})\), regressors generated
from the uniform distribution on \((-1,1)\) and
\(\boldsymbol{\Lambda}_{0}=\operatorname{diag}(1,2,0.5)\); in the
seemingly unrelated version the \(j\)-th equation has regressors
\(\boldsymbol{x}_{ij}^{\top}=(1,x_{ij})\). The errors are normal or
multivariate \(t\) with \(5\) degrees of freedom. The hypothesis is
uncorrelatedness, with \(r=3\), and the alternative is equicorrelation
with common correlation \(0.2\), so that a common correlation equal to
\(0\) gives the size. The nominal level is \(0.05\), there are \(2000\)
replicates, and the tuning parameter takes the values \(\beta=0\),
\(0.1\), \(0.2\) and \(0.3\). Three experiments are presented in turn,
each one followed by its results. The first one studies the tests
without contamination and with outlying responses, the second one the
bad leverage points and the screening of Remark \ref{rem-leverage}, and the third one
compares the tests with the classical ones.

In the first experiment the regressors are generated once and kept
fixed, and the iteration starts from the least squares estimator of each
equation. Without contamination the corrected test keeps the size for
normal and \(t_{5}\) errors in both models, whereas the uncorrected
classical test rejects in \(26\%\) to \(28\%\) of the samples under
\(t_{5}\) errors (Table~\ref{tbl-regsize}).

\needspace{19\baselineskip}

\begin{longtable}[]{@{}
  >{\raggedright\arraybackslash}p{(\linewidth - 14\tabcolsep) * \real{0.2824}}
  >{\centering\arraybackslash}p{(\linewidth - 14\tabcolsep) * \real{0.0706}}
  >{\raggedright\arraybackslash}p{(\linewidth - 14\tabcolsep) * \real{0.1059}}
  >{\centering\arraybackslash}p{(\linewidth - 14\tabcolsep) * \real{0.1176}}
  >{\centering\arraybackslash}p{(\linewidth - 14\tabcolsep) * \real{0.1059}}
  >{\centering\arraybackslash}p{(\linewidth - 14\tabcolsep) * \real{0.1059}}
  >{\centering\arraybackslash}p{(\linewidth - 14\tabcolsep) * \real{0.1059}}
  >{\centering\arraybackslash}p{(\linewidth - 14\tabcolsep) * \real{0.1059}}@{}}
\caption{Empirical sizes at the nominal level \(0.05\) for the
hypothesis of uncorrelatedness of the errors, \(p=3\), without
contamination.}\label{tbl-regsize}\tabularnewline
\toprule\noalign{}
\begin{minipage}[b]{\linewidth}\raggedright
Model
\end{minipage} & \begin{minipage}[b]{\linewidth}\centering
\(n\)
\end{minipage} & \begin{minipage}[b]{\linewidth}\raggedright
Errors
\end{minipage} & \begin{minipage}[b]{\linewidth}\centering
Statistic
\end{minipage} & \begin{minipage}[b]{\linewidth}\centering
\(\beta=0\)
\end{minipage} & \begin{minipage}[b]{\linewidth}\centering
\(\beta=0.1\)
\end{minipage} & \begin{minipage}[b]{\linewidth}\centering
\(\beta=0.2\)
\end{minipage} & \begin{minipage}[b]{\linewidth}\centering
\(\beta=0.3\)
\end{minipage} \\
\midrule\noalign{}
\endfirsthead
\toprule\noalign{}
\begin{minipage}[b]{\linewidth}\raggedright
Model
\end{minipage} & \begin{minipage}[b]{\linewidth}\centering
\(n\)
\end{minipage} & \begin{minipage}[b]{\linewidth}\raggedright
Errors
\end{minipage} & \begin{minipage}[b]{\linewidth}\centering
Statistic
\end{minipage} & \begin{minipage}[b]{\linewidth}\centering
\(\beta=0\)
\end{minipage} & \begin{minipage}[b]{\linewidth}\centering
\(\beta=0.1\)
\end{minipage} & \begin{minipage}[b]{\linewidth}\centering
\(\beta=0.2\)
\end{minipage} & \begin{minipage}[b]{\linewidth}\centering
\(\beta=0.3\)
\end{minipage} \\
\midrule\noalign{}
\endhead
\bottomrule\noalign{}
\endlastfoot
multivariate regression & 100 & normal & \(\widetilde{R}_{\beta,n}\) &
0.050 & 0.050 & 0.052 & 0.050 \\
& & & \(\widetilde{R}_{\beta,n}^{\ast}\) & 0.051 & 0.050 & 0.050 &
0.050 \\
& 100 & \(t_{5}\) & \(\widetilde{R}_{\beta,n}\) & 0.273 & 0.078 & 0.052
& 0.039 \\
& & & \(\widetilde{R}_{\beta,n}^{\ast}\) & 0.035 & 0.043 & 0.053 &
0.051 \\
& 200 & normal & \(\widetilde{R}_{\beta,n}\) & 0.056 & 0.058 & 0.054 &
0.056 \\
& & & \(\widetilde{R}_{\beta,n}^{\ast}\) & 0.053 & 0.055 & 0.058 &
0.056 \\
& 200 & \(t_{5}\) & \(\widetilde{R}_{\beta,n}\) & 0.281 & 0.079 & 0.048
& 0.043 \\
& & & \(\widetilde{R}_{\beta,n}^{\ast}\) & 0.048 & 0.054 & 0.052 &
0.053 \\
seemingly unrelated & 100 & normal & \(\widetilde{R}_{\beta,n}\) & 0.060
& 0.058 & 0.058 & 0.056 \\
& & & \(\widetilde{R}_{\beta,n}^{\ast}\) & 0.059 & 0.055 & 0.056 &
0.054 \\
& 100 & \(t_{5}\) & \(\widetilde{R}_{\beta,n}\) & 0.262 & 0.083 & 0.054
& 0.042 \\
& & & \(\widetilde{R}_{\beta,n}^{\ast}\) & 0.042 & 0.052 & 0.056 &
0.055 \\
\end{longtable}

In the contaminated samples of the first experiment the errors of
\(5\%\) of the observations are replaced by
\(\boldsymbol{\Lambda}_{0}^{1/2}(5+0.5V_{1},5+0.5V_{2},5+0.5V_{3})^{\top}\),
with \(V_{1},V_{2},V_{3}\) independent standard normal variables. The
three responses of a contaminated observation are then outlying in the
same direction, and these observations are referred to as outliers. The
hypothesis holds for the remaining observations, but in the outliers the
products of the residuals of two equations are large and positive, which
gives rise to a correlation between the residuals of the equations. For
\(\beta=0\) the hypothesis is therefore rejected in practically every
sample (Table~\ref{tbl-regpower}). For \(\beta>0\) the weight
\(\widetilde{w}_{i}\) of an outlier is approximately
\(\exp\{-75\beta/2\}\) when the estimators of the variances are close to
the diagonal elements of \(\boldsymbol{\Lambda}_{0}\), that is, \(0.02\)
for \(\beta=0.1\) and \(0.0005\) for \(\beta=0.2\). Accordingly
\(\beta=0.1\) is not sufficient, with sizes between \(0.08\) and
\(0.19\), and \(\beta\geq0.2\) keeps the size, with rejection
probabilities under the alternative between \(0.56\) and \(0.71\), close
to the ones obtained without contamination. For \(\beta=0.1\) the rejection
probabilities under the alternative, between \(0.88\) and \(0.92\), are
larger than without contamination because the size is not kept, and they
should not be interpreted as power.

\needspace{22\baselineskip}

\begin{longtable}[]{@{}
  >{\raggedright\arraybackslash}p{(\linewidth - 12\tabcolsep) * \real{0.3409}}
  >{\raggedright\arraybackslash}p{(\linewidth - 12\tabcolsep) * \real{0.1023}}
  >{\centering\arraybackslash}p{(\linewidth - 12\tabcolsep) * \real{0.1477}}
  >{\centering\arraybackslash}p{(\linewidth - 12\tabcolsep) * \real{0.1023}}
  >{\centering\arraybackslash}p{(\linewidth - 12\tabcolsep) * \real{0.1023}}
  >{\centering\arraybackslash}p{(\linewidth - 12\tabcolsep) * \real{0.1023}}
  >{\centering\arraybackslash}p{(\linewidth - 12\tabcolsep) * \real{0.1023}}@{}}
\caption{Empirical rejection probabilities of
\(\widetilde{R}_{\beta,n}^{\ast}\) at the nominal level \(0.05\),
\(p=3\), \(n=100\), least squares start, without and with outlying
responses (outliers); a common correlation equal to \(0\) gives the
size.}\label{tbl-regpower}\tabularnewline
\toprule\noalign{}
\begin{minipage}[b]{\linewidth}\raggedright
Model
\end{minipage} & \begin{minipage}[b]{\linewidth}\raggedright
Errors
\end{minipage} & \begin{minipage}[b]{\linewidth}\centering
Common correlation
\end{minipage} & \begin{minipage}[b]{\linewidth}\centering
\(\beta=0\)
\end{minipage} & \begin{minipage}[b]{\linewidth}\centering
\(\beta=0.1\)
\end{minipage} & \begin{minipage}[b]{\linewidth}\centering
\(\beta=0.2\)
\end{minipage} & \begin{minipage}[b]{\linewidth}\centering
\(\beta=0.3\)
\end{minipage} \\
\midrule\noalign{}
\endfirsthead
\toprule\noalign{}
\begin{minipage}[b]{\linewidth}\raggedright
Model
\end{minipage} & \begin{minipage}[b]{\linewidth}\raggedright
Errors
\end{minipage} & \begin{minipage}[b]{\linewidth}\centering
Common correlation
\end{minipage} & \begin{minipage}[b]{\linewidth}\centering
\(\beta=0\)
\end{minipage} & \begin{minipage}[b]{\linewidth}\centering
\(\beta=0.1\)
\end{minipage} & \begin{minipage}[b]{\linewidth}\centering
\(\beta=0.2\)
\end{minipage} & \begin{minipage}[b]{\linewidth}\centering
\(\beta=0.3\)
\end{minipage} \\
\midrule\noalign{}
\endhead
\bottomrule\noalign{}
\endlastfoot
multivariate regression & normal & 0 & 0.051 & 0.050 & 0.050 & 0.050 \\
& normal & 0.2 & 0.789 & 0.764 & 0.730 & 0.667 \\
& \(t_{5}\) & 0 & 0.035 & 0.043 & 0.053 & 0.051 \\
& \(t_{5}\) & 0.2 & 0.516 & 0.670 & 0.661 & 0.602 \\
seemingly unrelated & normal & 0.2 & 0.773 & 0.753 & 0.718 & 0.679 \\
& \(t_{5}\) & 0.2 & 0.529 & 0.681 & 0.657 & 0.604 \\
multivariate regression, outliers & normal & 0 & 1.000 & 0.080 & 0.042 &
0.046 \\
& normal & 0.2 & 1.000 & 0.888 & 0.705 & 0.646 \\
& \(t_{5}\) & 0 & 0.975 & 0.194 & 0.053 & 0.050 \\
& \(t_{5}\) & 0.2 & 0.995 & 0.914 & 0.629 & 0.556 \\
seemingly unrelated, outliers & normal & 0 & 1.000 & 0.087 & 0.052 &
0.052 \\
& normal & 0.2 & 1.000 & 0.878 & 0.713 & 0.663 \\
& \(t_{5}\) & 0 & 0.967 & 0.164 & 0.048 & 0.049 \\
& \(t_{5}\) & 0.2 & 0.998 & 0.923 & 0.657 & 0.576 \\
\end{longtable}

In the second experiment the model is the multivariate regression one,
the regressors are generated in every replicate and the iteration starts
from the least median of squares estimator (Rousseeuw, 1984) of each
equation. The contaminated observations have the outlying responses of
the first experiment and, in addition, \(x_{i1}=5\) or \(x_{i1}=1.5\),
values outside the interval \((-1,1)\) of the regressors, so that they
are bad leverage points. Without contamination, regressors generated
from the \(t\) distribution with \(3\) degrees of freedom are also
considered, whose high-leverage points follow the model and are good
leverage points. Every case is run without and with the screening of
Remark \ref{rem-leverage} (Table~\ref{tbl-regleverage}).

\needspace{24\baselineskip}

\begin{longtable}[]{@{}
  >{\raggedright\arraybackslash}p{(\linewidth - 12\tabcolsep) * \real{0.1154}}
  >{\raggedright\arraybackslash}p{(\linewidth - 12\tabcolsep) * \real{0.2821}}
  >{\centering\arraybackslash}p{(\linewidth - 12\tabcolsep) * \real{0.1410}}
  >{\centering\arraybackslash}p{(\linewidth - 12\tabcolsep) * \real{0.1154}}
  >{\centering\arraybackslash}p{(\linewidth - 12\tabcolsep) * \real{0.1154}}
  >{\centering\arraybackslash}p{(\linewidth - 12\tabcolsep) * \real{0.1154}}
  >{\centering\arraybackslash}p{(\linewidth - 12\tabcolsep) * \real{0.1154}}@{}}
\caption{Empirical sizes of \(\widetilde{R}_{\beta,n}^{\ast}\) at the
nominal level \(0.05\) without and with the screening of the regressors,
multivariate regression, \(p=3\), \(n=100\), regressors generated in
every replicate, least median of squares start; the bad leverage points
are \(5\%\) of the observations, with the value of \(x_{i1}\) which is
indicated and outlying responses.}\label{tbl-regleverage}\tabularnewline
\toprule\noalign{}
\begin{minipage}[b]{\linewidth}\raggedright
Errors
\end{minipage} & \begin{minipage}[b]{\linewidth}\raggedright
Leverage points
\end{minipage} & \begin{minipage}[b]{\linewidth}\centering
Screening
\end{minipage} & \begin{minipage}[b]{\linewidth}\centering
\(\beta=0\)
\end{minipage} & \begin{minipage}[b]{\linewidth}\centering
\(\beta=0.1\)
\end{minipage} & \begin{minipage}[b]{\linewidth}\centering
\(\beta=0.2\)
\end{minipage} & \begin{minipage}[b]{\linewidth}\centering
\(\beta=0.3\)
\end{minipage} \\
\midrule\noalign{}
\endfirsthead
\toprule\noalign{}
\begin{minipage}[b]{\linewidth}\raggedright
Errors
\end{minipage} & \begin{minipage}[b]{\linewidth}\raggedright
Leverage points
\end{minipage} & \begin{minipage}[b]{\linewidth}\centering
Screening
\end{minipage} & \begin{minipage}[b]{\linewidth}\centering
\(\beta=0\)
\end{minipage} & \begin{minipage}[b]{\linewidth}\centering
\(\beta=0.1\)
\end{minipage} & \begin{minipage}[b]{\linewidth}\centering
\(\beta=0.2\)
\end{minipage} & \begin{minipage}[b]{\linewidth}\centering
\(\beta=0.3\)
\end{minipage} \\
\midrule\noalign{}
\endhead
\bottomrule\noalign{}
\endlastfoot
normal & none & no & 0.046 & 0.047 & 0.050 & 0.054 \\
& & yes & 0.045 & 0.048 & 0.050 & 0.054 \\
& \(x_{i1}=5\) & no & 0.848 & 0.722 & 0.140 & 0.094 \\
& & yes & 0.051 & 0.051 & 0.054 & 0.053 \\
& \(x_{i1}=1.5\) & no & 1.000 & 0.098 & 0.056 & 0.056 \\
& & yes & 0.668 & 0.068 & 0.053 & 0.055 \\
& none, \(t_{3}\) regressors & no & 0.048 & 0.048 & 0.044 & 0.043 \\
& & yes & 0.055 & 0.058 & 0.050 & 0.048 \\
\(t_{5}\) & none & no & 0.037 & 0.054 & 0.055 & 0.052 \\
& & yes & 0.035 & 0.054 & 0.054 & 0.050 \\
& \(x_{i1}=5\) & no & 0.342 & 0.565 & 0.194 & 0.102 \\
& & yes & 0.040 & 0.049 & 0.054 & 0.052 \\
& \(x_{i1}=1.5\) & no & 0.960 & 0.274 & 0.055 & 0.056 \\
& & yes & 0.583 & 0.128 & 0.056 & 0.056 \\
& none, \(t_{3}\) regressors & no & 0.042 & 0.045 & 0.048 & 0.048 \\
& & yes & 0.045 & 0.052 & 0.050 & 0.051 \\
\end{longtable}

With bad leverage points and no screening the test does not keep the
size when \(x_{i1}=5\), with sizes \(0.14\) and \(0.09\) for
\(\beta=0.2\) and \(0.3\) under normal errors and \(0.19\) and \(0.10\)
under \(t_{5}\) errors, whereas the screening discards all of them and
the size is kept for every \(\beta\). When \(x_{i1}=1.5\) the screening
retains on average \(2.85\) of the \(5\) contaminated observations, and
the size is kept for \(\beta\geq0.2\) with or without screening, so that
the screening and the tuning parameter protect against different kinds
of contamination. The screening has a cost when there are good leverage
points. With \(x_{i1}=5\) the rejection probabilities under the
alternative after the screening are \(0.70\) and \(0.64\) for
\(\beta=0.2\) and \(0.3\) under normal errors, against \(0.73\) and
\(0.67\) without contamination and without screening; with regressors
generated from the \(t\) distribution with \(3\) degrees of freedom,
\(13.7\) observations out of \(100\) are discarded on average, the size
is kept, and the rejection probabilities under the alternative for
\(\beta=0.2\) and \(0.3\) decrease from \(0.73\) and \(0.67\) to
\(0.66\) and \(0.60\) under normal errors, and from \(0.64\) and
\(0.59\) to \(0.58\) and \(0.52\) under \(t_{5}\) errors.

The third experiment, also for the multivariate regression model with
the regressors generated in every replicate, and with the least squares
start, compares \(\widetilde{R}_{\beta,n}^{\ast}\) with the test of
Breusch and Pagan (1980) and with its heteroscedasticity robust version
of Halunga et al.~(2017), \(\sum_{j<k}\widehat{\gamma}_{jk}^{2}\) with
\(\widehat{\gamma}_{jk}=\sum_{i=1}^{n}\widehat{\epsilon}_{ij}\widehat{\epsilon}_{ik}/(\sum_{i=1}^{n}\widehat{\epsilon}_{ij}^{2}\widehat{\epsilon}_{ik}^{2})^{1/2}\)
and \(\widehat{\epsilon}_{ij}\) the least squares residuals, both
referred to the chi-square distribution with \(r\) degrees of freedom.
In addition to normal and \(t_{5}\) errors it includes heteroscedastic
errors, normal errors multiplied by \(\exp\{x_{i1}\}\), which do not
satisfy (A1), and every case is run without and with the outliers of the
first experiment (Table~\ref{tbl-competitors}).

\begin{longtable}[]{@{}
  >{\raggedright\arraybackslash}p{(\linewidth - 16\tabcolsep) * \real{0.0909}}
  >{\centering\arraybackslash}p{(\linewidth - 16\tabcolsep) * \real{0.1136}}
  >{\centering\arraybackslash}p{(\linewidth - 16\tabcolsep) * \real{0.1136}}
  >{\centering\arraybackslash}p{(\linewidth - 16\tabcolsep) * \real{0.1136}}
  >{\centering\arraybackslash}p{(\linewidth - 16\tabcolsep) * \real{0.1136}}
  >{\centering\arraybackslash}p{(\linewidth - 16\tabcolsep) * \real{0.1136}}
  >{\centering\arraybackslash}p{(\linewidth - 16\tabcolsep) * \real{0.1136}}
  >{\centering\arraybackslash}p{(\linewidth - 16\tabcolsep) * \real{0.1136}}
  >{\centering\arraybackslash}p{(\linewidth - 16\tabcolsep) * \real{0.1136}}@{}}
\caption{Empirical rejection probabilities at the nominal level \(0.05\)
of the test of Breusch and Pagan (1980), BP, of the test of Halunga et
al.~(2017), HOY, and of \(\widetilde{R}_{\beta,n}^{\ast}\), multivariate
regression, \(p=3\), \(n=100\), regressors generated in every replicate,
without and with outlying responses and with normal, \(t_{5}\) and
heteroscedastic errors; \(\rho\) is the common correlation, and
\(\rho=0\) gives the size.}\label{tbl-competitors}\tabularnewline
\toprule\noalign{}
\begin{minipage}[b]{\linewidth}\raggedright
Errors
\end{minipage} & \begin{minipage}[b]{\linewidth}\centering
Outliers
\end{minipage} & \begin{minipage}[b]{\linewidth}\centering
\(\rho\)
\end{minipage} & \begin{minipage}[b]{\linewidth}\centering
BP
\end{minipage} & \begin{minipage}[b]{\linewidth}\centering
HOY
\end{minipage} & \begin{minipage}[b]{\linewidth}\centering
\(\beta=0\)
\end{minipage} & \begin{minipage}[b]{\linewidth}\centering
\(\beta=0.1\)
\end{minipage} & \begin{minipage}[b]{\linewidth}\centering
\(\beta=0.2\)
\end{minipage} & \begin{minipage}[b]{\linewidth}\centering
\(\beta=0.3\)
\end{minipage} \\
\midrule\noalign{}
\endfirsthead
\toprule\noalign{}
\begin{minipage}[b]{\linewidth}\raggedright
Errors
\end{minipage} & \begin{minipage}[b]{\linewidth}\centering
Outliers
\end{minipage} & \begin{minipage}[b]{\linewidth}\centering
\(\rho\)
\end{minipage} & \begin{minipage}[b]{\linewidth}\centering
BP
\end{minipage} & \begin{minipage}[b]{\linewidth}\centering
HOY
\end{minipage} & \begin{minipage}[b]{\linewidth}\centering
\(\beta=0\)
\end{minipage} & \begin{minipage}[b]{\linewidth}\centering
\(\beta=0.1\)
\end{minipage} & \begin{minipage}[b]{\linewidth}\centering
\(\beta=0.2\)
\end{minipage} & \begin{minipage}[b]{\linewidth}\centering
\(\beta=0.3\)
\end{minipage} \\
\midrule\noalign{}
\endhead
\bottomrule\noalign{}
\endlastfoot
normal & no & 0 & 0.044 & 0.044 & 0.046 & 0.047 & 0.050 & 0.054 \\
& & 0.2 & 0.788 & 0.774 & 0.775 & 0.761 & 0.726 & 0.668 \\
& yes & 0 & 1.000 & 1.000 & 1.000 & 0.084 & 0.056 & 0.056 \\
& & 0.2 & 1.000 & 1.000 & 1.000 & 0.875 & 0.716 & 0.649 \\
\(t_{5}\) & no & 0 & 0.261 & 0.040 & 0.037 & 0.054 & 0.055 & 0.052 \\
& & 0.2 & 0.792 & 0.540 & 0.518 & 0.670 & 0.643 & 0.588 \\
& yes & 0 & 1.000 & 0.973 & 0.967 & 0.185 & 0.054 & 0.056 \\
& & 0.2 & 1.000 & 0.997 & 0.995 & 0.918 & 0.648 & 0.564 \\
heterosc. & no & 0 & 0.285 & 0.052 & 0.056 & 0.056 & 0.054 & 0.053 \\
& & 0.2 & 0.777 & 0.471 & 0.470 & 0.549 & 0.508 & 0.442 \\
& yes & 0 & 1.000 & 0.978 & 0.977 & 0.184 & 0.053 & 0.054 \\
& & 0.2 & 1.000 & 1.000 & 1.000 & 0.846 & 0.506 & 0.428 \\
\end{longtable}

The test of Halunga et al.~(2017) keeps the size under \(t_{5}\) and
under heteroscedastic errors, where the test of Breusch and Pagan (1980)
rejects in \(26\%\) to \(29\%\) of the samples, and
\(\widetilde{R}_{0,n}^{\ast}\) behaves as that test in every row of
Table~\ref{tbl-competitors}. With outlying responses both reject in more
than \(96\%\) of the samples under the null hypothesis, whereas
\(\widetilde{R}_{\beta,n}^{\ast}\) with \(\beta\geq0.2\) keeps the size
in the six cases. Without contamination the tests with \(\beta>0\) are
also more powerful than the test of Halunga et al.~(2017) when the
errors are not normal, with rejection probabilities \(0.643\) against
\(0.540\) for \(\beta=0.2\) under \(t_{5}\) errors, and \(0.914\)
against \(0.798\) for \(n=200\); under normal errors the loss of power
for \(\beta=0.2\) is from \(0.774\) to \(0.726\). The heteroscedastic
errors are outside the conditions of Theorem \ref{thm-reg}, and for them
the size of \(\widetilde{R}_{\beta,n}^{\ast}\) is kept for \(n=100\),
with values \(0.061\) and \(0.065\) for \(\beta=0.2\) and \(0.3\) when
\(n=200\).

\subsection{Illustration, the Grunfeld investment
data}\label{sec-grunfeld}

The seemingly unrelated regressions of gross investment on market value
and capital stock of several firms, for the years 1935 to 1954, are the
classical example for the Lagrange multiplier test of diagonality; we
use the version of the data of Kleiber and Zeileis (2010). We consider
the three firms of Peremans and Van Aelst (2018), General Electric,
Westinghouse and Diamond Match, so that \(p=3\), \(r=3\) and \(n=20\),
and with this sample size the asymptotic approximation is only
indicative. Table~\ref{tbl-grunfeld} gives the test-statistics on a grid
of values of \(\beta\), together with the number of observations whose
weight \(\widetilde{w}_{i}\) is smaller than \(0.05\); the least squares
start and the least median of squares start lead to the same restricted
fit for every \(\beta\).

\needspace{14\baselineskip}

\begin{longtable}[]{@{}
  >{\centering\arraybackslash}p{(\linewidth - 12\tabcolsep) * \real{0.1429}}
  >{\centering\arraybackslash}p{(\linewidth - 12\tabcolsep) * \real{0.1429}}
  >{\centering\arraybackslash}p{(\linewidth - 12\tabcolsep) * \real{0.1429}}
  >{\centering\arraybackslash}p{(\linewidth - 12\tabcolsep) * \real{0.1429}}
  >{\centering\arraybackslash}p{(\linewidth - 12\tabcolsep) * \real{0.1429}}
  >{\centering\arraybackslash}p{(\linewidth - 12\tabcolsep) * \real{0.1429}}
  >{\centering\arraybackslash}p{(\linewidth - 12\tabcolsep) * \real{0.1429}}@{}}
\caption{Uncorrelatedness of the errors of the investment equations of
General Electric, Westinghouse and Diamond Match,
\(n=20\).}\label{tbl-grunfeld}\tabularnewline
\toprule\noalign{}
\begin{minipage}[b]{\linewidth}\centering
\(\beta\)
\end{minipage} & \begin{minipage}[b]{\linewidth}\centering
\(\widetilde{R}_{\beta,n}\)
\end{minipage} & \begin{minipage}[b]{\linewidth}\centering
p-value
\end{minipage} & \begin{minipage}[b]{\linewidth}\centering
\(\widehat{\tau}\)
\end{minipage} & \begin{minipage}[b]{\linewidth}\centering
\(\widetilde{R}_{\beta,n}^{\ast}\)
\end{minipage} & \begin{minipage}[b]{\linewidth}\centering
p-value
\end{minipage} & \begin{minipage}[b]{\linewidth}\centering
\(\widetilde{w}_{i}<0.05\)
\end{minipage} \\
\midrule\noalign{}
\endfirsthead
\toprule\noalign{}
\begin{minipage}[b]{\linewidth}\centering
\(\beta\)
\end{minipage} & \begin{minipage}[b]{\linewidth}\centering
\(\widetilde{R}_{\beta,n}\)
\end{minipage} & \begin{minipage}[b]{\linewidth}\centering
p-value
\end{minipage} & \begin{minipage}[b]{\linewidth}\centering
\(\widehat{\tau}\)
\end{minipage} & \begin{minipage}[b]{\linewidth}\centering
\(\widetilde{R}_{\beta,n}^{\ast}\)
\end{minipage} & \begin{minipage}[b]{\linewidth}\centering
p-value
\end{minipage} & \begin{minipage}[b]{\linewidth}\centering
\(\widetilde{w}_{i}<0.05\)
\end{minipage} \\
\midrule\noalign{}
\endhead
\bottomrule\noalign{}
\endlastfoot
0 & 23.482 & \(<0.0001\) & 1.185 & 19.825 & 0.0002 & 0 \\
0.05 & 25.624 & \(<0.0001\) & 1.270 & 20.176 & 0.0002 & 0 \\
0.10 & 27.272 & \(<0.0001\) & 1.319 & 20.682 & 0.0001 & 0 \\
0.15 & 27.971 & \(<0.0001\) & 1.307 & 21.395 & 0.0001 & 0 \\
0.20 & 12.177 & 0.0068 & 0.910 & 13.379 & 0.0039 & 3 \\
0.25 & 2.302 & 0.5122 & 0.678 & 3.397 & 0.3344 & 6 \\
0.30 & 1.109 & 0.7749 & 0.580 & 1.913 & 0.5908 & 8 \\
\end{longtable}

For \(\beta=0\) the value \(23.482\) is the classical test-statistic.
For \(\beta\leq0.15\) no weight is smaller than \(0.35\) and the
conclusion is that of the classical test. For \(\beta=0.2\), which is
close to the value \(\beta_{0.10}(3)=0.208\) of
Table~\ref{tbl-betadelta}, the years 1947, 1948 and 1954 have weights
\(0.007\), \(0.000\) and \(0.000\), and the year 1946 has weight
\(0.105\), the following one being \(0.135\); these are the four years
identified as outlying by Peremans and Van Aelst (2018) with
MM-estimators. Uncorrelatedness is still rejected, with
\(\widetilde{R}_{\beta,n}^{\ast}=13.379\) and p-value \(0.0039\), in
agreement with the value \(14.825\) and the asymptotic p-value \(0.003\)
of their test-statistic. For \(\beta\geq0.25\) six or more of the twenty
observations have a weight smaller than \(0.05\), and with nine
regression coefficients the restricted fit depends on too few
observations for the test to be interpreted.

The weights can be compared with the classical diagnostics of each
equation fitted by least squares, the diagonal elements \(h_{ii}\) of
its Hat matrix, the standardized residuals and Cook's distances (Cook,
1977), which join the residual and the leverage.
Table~\ref{tbl-diagnostics} gives, for the years with a weight smaller
than \(0.2\) for \(\beta=\beta_{0.10}(3)=0.208\) or with some diagnostic
above the usual reference values, \(2(q+1)/n=0.3\) for \(h_{ii}\) and
\(4/n=0.2\) for Cook's distance, the largest value over the three
equations of \(h_{ii}\), of the absolute value of the standardized
residual, \(|r_{i}|\), and of Cook's distance, \(D_{i}\).

\needspace{16\baselineskip}

\begin{longtable}[]{@{}
  >{\centering\arraybackslash}p{(\linewidth - 8\tabcolsep) * \real{0.1463}}
  >{\centering\arraybackslash}p{(\linewidth - 8\tabcolsep) * \real{0.2195}}
  >{\centering\arraybackslash}p{(\linewidth - 8\tabcolsep) * \real{0.2195}}
  >{\centering\arraybackslash}p{(\linewidth - 8\tabcolsep) * \real{0.2195}}
  >{\centering\arraybackslash}p{(\linewidth - 8\tabcolsep) * \real{0.1951}}@{}}
\caption{Grunfeld data, diagnostics of the least squares fit of each
equation and weights of the restricted fit for
\(\beta=0.208\).}\label{tbl-diagnostics}\tabularnewline
\toprule\noalign{}
\begin{minipage}[b]{\linewidth}\centering
Year
\end{minipage} & \begin{minipage}[b]{\linewidth}\centering
\(\max h_{ii}\)
\end{minipage} & \begin{minipage}[b]{\linewidth}\centering
\(\max \lvert r_{i}\rvert\)
\end{minipage} & \begin{minipage}[b]{\linewidth}\centering
\(\max D_{i}\)
\end{minipage} & \begin{minipage}[b]{\linewidth}\centering
\(\widetilde{w}_{i}\)
\end{minipage} \\
\midrule\noalign{}
\endfirsthead
\toprule\noalign{}
\begin{minipage}[b]{\linewidth}\centering
Year
\end{minipage} & \begin{minipage}[b]{\linewidth}\centering
\(\max h_{ii}\)
\end{minipage} & \begin{minipage}[b]{\linewidth}\centering
\(\max \lvert r_{i}\rvert\)
\end{minipage} & \begin{minipage}[b]{\linewidth}\centering
\(\max D_{i}\)
\end{minipage} & \begin{minipage}[b]{\linewidth}\centering
\(\widetilde{w}_{i}\)
\end{minipage} \\
\midrule\noalign{}
\endhead
\bottomrule\noalign{}
\endlastfoot
1935 & 0.302 & 0.368 & 0.020 & 0.597 \\
1937 & 0.379 & 0.431 & 0.026 & 0.988 \\
1941 & 0.090 & 1.765 & 0.094 & 0.162 \\
1946 & 0.093 & 2.192 & 0.133 & 0.079 \\
1947 & 0.117 & 1.643 & 0.109 & 0.004 \\
1948 & 0.116 & 2.691 & 0.148 & 0.000 \\
1950 & 0.155 & 1.456 & 0.126 & 0.108 \\
1953 & 0.352 & 1.375 & 0.342 & 0.961 \\
1954 & 0.472 & 1.996 & 1.187 & 0.000 \\
\end{longtable}

The year 1954 is a bad leverage point, with \(h_{ii}\) equal to
\(0.413\), \(0.348\) and \(0.472\) in the three equations and Cook's
distances \(0.477\) and \(1.187\) in the equations of Westinghouse and
Diamond Match, and its weight is zero. The years 1946, 1947 and 1948 are
not high-leverage points and their Cook's distances are below the
reference value in every equation, but their residuals are moderately
large in several equations at the same time, \(1.643\), \(1.568\) and
\(1.599\) in 1947, and they are downweighted because the weight depends
on the residuals of the three equations jointly; the same happens, to a
lesser extent, in 1941 and 1950. The years 1935, 1937 and 1953 exceed
the reference value of \(h_{ii}\) in one equation and keep weights
\(0.597\), \(0.988\) and \(0.961\); the year 1953 also exceeds the
reference value of Cook's distance in the equation of Westinghouse,
\(0.342\), with residuals \(0.207\), \(1.375\) and \(1.023\) which are
not jointly large. For these data the high-leverage point with the
largest Cook's distances, the year 1954, has a large residual at the
restricted fit, so that it is downweighted by the tuning parameter and
no screening is needed.

\begin{figure}[!htb]

\centering{

\pandocbounded{\includegraphics[keepaspectratio]{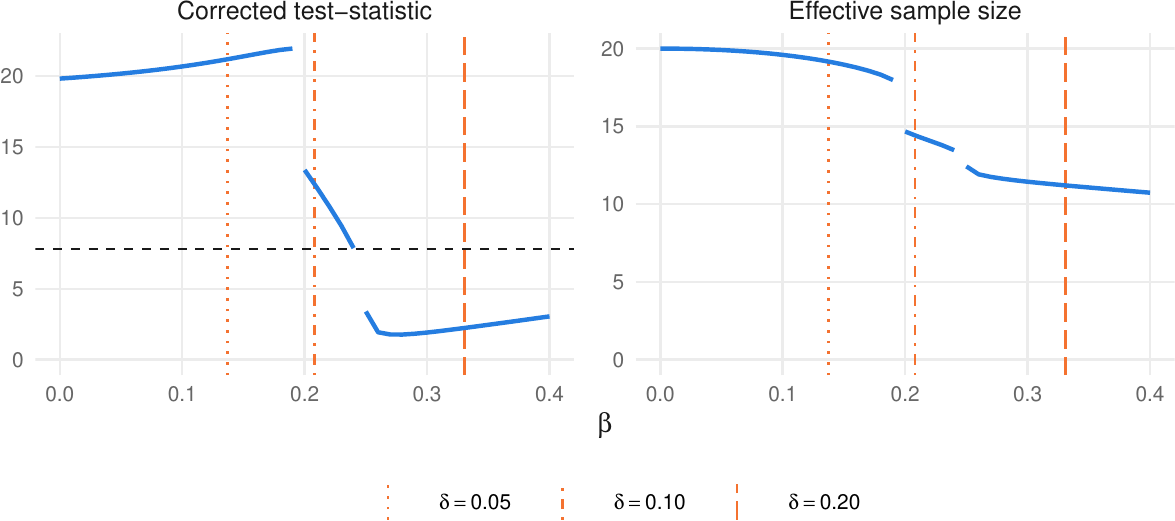}}

}

\caption{\label{fig-grunfeld}Grunfeld data, General Electric,
Westinghouse and Diamond Match. Corrected test-statistic, with the
critical value at the nominal level \(0.05\) (dashed), and effective
sample size, as functions of \(\beta\). The vertical lines are the
values \(\beta_{\delta}(3)\) of the tuning parameter for
\(\delta=0.05\), \(0.10\) and \(0.20\).}

\end{figure}

Figure~\ref{fig-grunfeld} shows the corrected test-statistic and the
effective sample size
\(n_{\beta}=(\sum_{i=1}^{n}\widetilde{w}_{i})^{2}/\sum_{i=1}^{n}\widetilde{w}_{i}^{2}\)
as functions of \(\beta\), together with the values
\(\beta_{\delta}(3)\) of Table~\ref{tbl-betadelta} for \(\delta=0.05\),
\(0.10\) and \(0.20\). The curve of the test-statistic has two
discontinuities, between \(\beta=0.19\) and \(0.20\) and between
\(\beta=0.24\) and \(0.25\), at which the solution of the estimating
equations changes and the effective sample size decreases from \(18.0\)
to \(14.7\) and then to about \(12\). For \(\delta=0.05\) and
\(\delta=0.10\) the proposed values of the tuning parameter, \(0.137\)
and \(0.208\), lead to the rejection of uncorrelatedness, with
\(\widetilde{R}_{\beta,n}^{\ast}=21.194\) and \(12.383\) and p-values
\(0.0001\) and \(0.0062\). Between the two discontinuities the
test-statistic decreases from \(13.4\) for \(\beta=0.20\) to \(7.9\) for
\(\beta=0.24\), close to the critical value \(7.815\). This decrease
accompanies the loss of effective sample size, from \(14.7\) to
\(13.5\), and it reflects the loss of the information which is needed to
reject and not a weaker correlation; the tuning parameter is fixed from
\(\delta\) and \(p\) before the data are examined, and for
\(\beta_{0.10}(3)=0.208\) the effective sample size is \(14.4\). For
\(\delta=0.20\) the value \(0.331\), for which
\(\widetilde{R}_{\beta,n}^{\ast}=2.237\), is in the region in which the
effective sample size is \(11.2\), smaller than the number of parameters
of the restricted model, which is \(12\), so that with samples of this
size the choice of \(\delta\) should take into account the effective
sample size.

\subsection{Illustration, the High School and Beyond
data}\label{sec-hsb}

The second example has a larger sample size. The data are \(n=200\)
students sampled at random from the High School and Beyond survey
(National Center for Education Statistics, 2006), available in the R
package openintro (Çetinkaya-Rundel et al., 2026). The scores in reading
and in mathematics are modelled by two seemingly unrelated regressions,
the first one on gender, socioeconomic status and the score in social
studies, and the second one on gender, socioeconomic status and the
score in science, so that \(p=2\) and \(r=1\); socioeconomic status has
three categories and enters each equation through two indicator
variables. These data are a common teaching example for this model.

\needspace{11\baselineskip}

\begin{longtable}[]{@{}
  >{\centering\arraybackslash}p{(\linewidth - 12\tabcolsep) * \real{0.1429}}
  >{\centering\arraybackslash}p{(\linewidth - 12\tabcolsep) * \real{0.1429}}
  >{\centering\arraybackslash}p{(\linewidth - 12\tabcolsep) * \real{0.1429}}
  >{\centering\arraybackslash}p{(\linewidth - 12\tabcolsep) * \real{0.1429}}
  >{\centering\arraybackslash}p{(\linewidth - 12\tabcolsep) * \real{0.1429}}
  >{\centering\arraybackslash}p{(\linewidth - 12\tabcolsep) * \real{0.1429}}
  >{\centering\arraybackslash}p{(\linewidth - 12\tabcolsep) * \real{0.1429}}@{}}
\caption{Uncorrelatedness of the errors of the equations of the scores
in reading and in mathematics, \(n=200\).}\label{tbl-hsb}\tabularnewline
\toprule\noalign{}
\begin{minipage}[b]{\linewidth}\centering
\(\beta\)
\end{minipage} & \begin{minipage}[b]{\linewidth}\centering
\(\widetilde{R}_{\beta,n}\)
\end{minipage} & \begin{minipage}[b]{\linewidth}\centering
p-value
\end{minipage} & \begin{minipage}[b]{\linewidth}\centering
\(\widehat{\tau}\)
\end{minipage} & \begin{minipage}[b]{\linewidth}\centering
\(\widetilde{R}_{\beta,n}^{\ast}\)
\end{minipage} & \begin{minipage}[b]{\linewidth}\centering
p-value
\end{minipage} & \begin{minipage}[b]{\linewidth}\centering
smallest \(\widetilde{w}_{i}\)
\end{minipage} \\
\midrule\noalign{}
\endfirsthead
\toprule\noalign{}
\begin{minipage}[b]{\linewidth}\centering
\(\beta\)
\end{minipage} & \begin{minipage}[b]{\linewidth}\centering
\(\widetilde{R}_{\beta,n}\)
\end{minipage} & \begin{minipage}[b]{\linewidth}\centering
p-value
\end{minipage} & \begin{minipage}[b]{\linewidth}\centering
\(\widehat{\tau}\)
\end{minipage} & \begin{minipage}[b]{\linewidth}\centering
\(\widetilde{R}_{\beta,n}^{\ast}\)
\end{minipage} & \begin{minipage}[b]{\linewidth}\centering
p-value
\end{minipage} & \begin{minipage}[b]{\linewidth}\centering
smallest \(\widetilde{w}_{i}\)
\end{minipage} \\
\midrule\noalign{}
\endhead
\bottomrule\noalign{}
\endlastfoot
0 & 7.771 & 0.0053 & 1.145 & 6.785 & 0.0092 & 1.000 \\
0.10 & 9.881 & 0.0017 & 1.060 & 9.321 & 0.0023 & 0.425 \\
0.20 & 11.140 & 0.0008 & 1.043 & 10.681 & 0.0011 & 0.176 \\
0.30 & 11.648 & 0.0006 & 1.037 & 11.231 & 0.0008 & 0.073 \\
\end{longtable}

For \(\beta=0\) the value \(7.771\) is the classical test-statistic
\(nr_{12}^{2}\), with \(r_{12}=0.197\). Uncorrelatedness is rejected for
every \(\beta\), the estimates of \(\tau(\beta,g)\) are between \(1.04\)
and \(1.15\), no observation has a weight smaller than \(0.05\) for
\(\beta\leq0.3\), and the two starts lead to the same restricted fit
(Table~\ref{tbl-hsb}). In contrast with the Grunfeld data, the
test-statistic changes smoothly with \(\beta\), and the conclusion of
the classical test is confirmed, with a smaller p-value, by the tests
with \(\beta>0\).

\begin{figure}[!htb]

\centering{

\pandocbounded{\includegraphics[keepaspectratio]{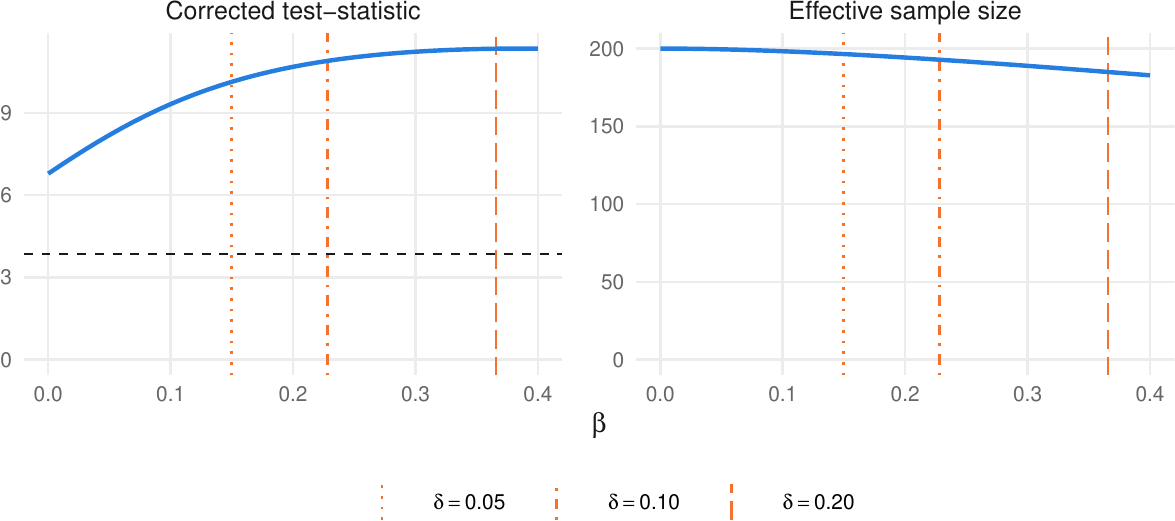}}

}

\caption{\label{fig-hsb}High School and Beyond data. Corrected
test-statistic, with the critical value at the nominal level \(0.05\)
(dashed), and effective sample size, as functions of \(\beta\). The
vertical lines are the values \(\beta_{\delta}(2)\) of the tuning
parameter for \(\delta=0.05\), \(0.10\) and \(0.20\).}

\end{figure}

Figure~\ref{fig-hsb} is the counterpart of Figure~\ref{fig-grunfeld}.
The corrected test-statistic has no discontinuity and is above the
critical value for every \(\beta\); for the three values
\(\beta_{\delta}(2)\), which are \(0.150\), \(0.228\) and \(0.366\), it
is \(10.130\), \(10.897\) and \(11.341\), with p-values \(0.0015\),
\(0.0010\) and \(0.0008\). The effective sample size decreases slowly,
and it is \(184.9\) for \(\beta=0.366\).

\section{Concluding remarks}\label{sec-conclusions}

The Rao's \(\beta\)-score tests on the correlation matrix of the errors
require only a weighted least squares fit under the null hypothesis,
their corrected version has a chi-square distribution under the null
hypothesis over the elliptical family, and the tuning parameter can be
fixed in advance from the loss of efficiency under normality which is
tolerated. Three limitations should be kept in mind. The protection is
against the contamination of complete observations, by the tuning
parameter when the responses are outlying and by the screening of the
regressors when there are bad leverage points (Remark
\ref{rem-leverage}). The asymptotic results refer to the solution of the
estimating equations which is closest to the functional (Proposition
\ref{prp-root}), and with small samples the estimating equations may
have several roots, as the Grunfeld data show for the larger values of
\(\beta\). The comparison with the test of Peremans and Van Aelst (2018)
has been made on those data, for which both procedures identify the same
outlying years and lead to the same conclusion, and not by simulation.
Finally, since the estimating function of the regression coefficients
and that of the scatter matrix are asymptotically unrelated (Lemma
\ref{lem-parity}), Rao's \(\beta\)-score tests for linear restrictions
on the regression coefficients across equations can be studied
separately from the tests considered here.

\section*{Appendix}\label{appendix}
\addcontentsline{toc}{section}{Appendix}

\subsection*{Two lemmas}\label{two-lemmas}
\addcontentsline{toc}{subsection}{Two lemmas}

For \(\boldsymbol{\epsilon}\in\mathbb{R}^{p}\) and a positive definite
matrix \(\boldsymbol{\Sigma}\) let \[
\begin{aligned}\boldsymbol{\psi}_{\beta}^{\boldsymbol{\mu}}(\boldsymbol{\epsilon};\boldsymbol{\Sigma})&=a_{\beta}(\boldsymbol{\Sigma})w_{\beta}(\boldsymbol{\epsilon};\boldsymbol{\Sigma})\boldsymbol{\Sigma}^{-1}\boldsymbol{\epsilon},\\ \boldsymbol{\psi}_{\beta}^{\boldsymbol{\Sigma}}(\boldsymbol{\epsilon};\boldsymbol{\Sigma})&=\frac{a_{\beta}(\boldsymbol{\Sigma})}{2}\boldsymbol{G}_{p}^{\top}(\boldsymbol{\Sigma}^{-1}\otimes\boldsymbol{\Sigma}^{-1})\operatorname{vec}\left(w_{\beta}(\boldsymbol{\epsilon};\boldsymbol{\Sigma})(\boldsymbol{\epsilon}\boldsymbol{\epsilon}^{\top}-\boldsymbol{\Sigma})+\beta(\beta+1)^{-(\frac{p}{2}+1)}\boldsymbol{\Sigma}\right),\end{aligned}
\] so that, by (\ref{eq-UB}) and (\ref{eq-US}),
\(\boldsymbol{U}_{\beta,n}^{\boldsymbol{B}}(\boldsymbol{\theta})=\frac{1}{n}\sum_{i=1}^{n}\boldsymbol{\psi}_{\beta}^{\boldsymbol{\mu}}(\boldsymbol{\epsilon}_{i}(\boldsymbol{B});\boldsymbol{\Sigma})\otimes\boldsymbol{x}_{i}\)
and
\(\boldsymbol{U}_{\beta,n}^{\boldsymbol{\Sigma}}(\boldsymbol{\theta})=\frac{1}{n}\sum_{i=1}^{n}\boldsymbol{\psi}_{\beta}^{\boldsymbol{\Sigma}}(\boldsymbol{\epsilon}_{i}(\boldsymbol{B});\boldsymbol{\Sigma})\).

\begin{lemma}[]\protect\hypertarget{lem-parity}{}\label{lem-parity}

Let \(\beta>0\), let \(\boldsymbol{\Sigma}\) be positive definite and
let \(\boldsymbol{\epsilon}\) be a random vector such that
\(\boldsymbol{\epsilon}\) and \(-\boldsymbol{\epsilon}\) are identically
distributed. Then \[
\begin{gathered}\operatorname{E}\left[\frac{\partial}{\partial\boldsymbol{\epsilon}^{\top}}\boldsymbol{\psi}_{\beta}^{\boldsymbol{\Sigma}}(\boldsymbol{\epsilon};\boldsymbol{\Sigma})\right]=\boldsymbol{0},
\qquad
\operatorname{E}\left[\frac{\partial}{\partial\operatorname{vech}^{\top}(\boldsymbol{\Sigma})}\boldsymbol{\psi}_{\beta}^{\boldsymbol{\mu}}(\boldsymbol{\epsilon};\boldsymbol{\Sigma})\right]=\boldsymbol{0},\\
\operatorname{E}\left[\boldsymbol{\psi}_{\beta}^{\boldsymbol{\mu}}(\boldsymbol{\epsilon};\boldsymbol{\Sigma})\right]=\boldsymbol{0}_{p},
\qquad
\operatorname{E}\left[\boldsymbol{\psi}_{\beta}^{\boldsymbol{\mu}}(\boldsymbol{\epsilon};\boldsymbol{\Sigma})\boldsymbol{\psi}_{\beta}^{\boldsymbol{\Sigma}\top}(\boldsymbol{\epsilon};\boldsymbol{\Sigma})\right]=\boldsymbol{0}.\end{gathered}
\] Consequently, in model (\ref{eq-model}) with errors which are
symmetric about the origin, for every design matrix and every positive
definite \(\boldsymbol{\Sigma}\), with
\(\boldsymbol{\theta}=(\operatorname{vec}^{\top}(\boldsymbol{B}_{0}),\operatorname{vech}^{\top}(\boldsymbol{\Sigma}))^{\top}\),
\[
\operatorname{E}\left[\frac{\partial}{\partial\operatorname{vec}^{\top}(\boldsymbol{B})}\boldsymbol{U}_{\beta,n}^{\boldsymbol{\Sigma}}(\boldsymbol{\theta})\right]=\boldsymbol{0},
\qquad
\operatorname{E}\left[\frac{\partial}{\partial\operatorname{vech}^{\top}(\boldsymbol{\Sigma})}\boldsymbol{U}_{\beta,n}^{\boldsymbol{B}}(\boldsymbol{\theta})\right]=\boldsymbol{0},
\qquad
\operatorname{Cov}\left[\boldsymbol{U}_{\beta,n}^{\boldsymbol{B}}(\boldsymbol{\theta}),\boldsymbol{U}_{\beta,n}^{\boldsymbol{\Sigma}}(\boldsymbol{\theta})\right]=\boldsymbol{0}.
\]

\end{lemma}

Proof. The function
\(\boldsymbol{\epsilon}\mapsto\boldsymbol{\psi}_{\beta}^{\boldsymbol{\Sigma}}(\boldsymbol{\epsilon};\boldsymbol{\Sigma})\)
is even, so the matrix of its first derivatives with respect to
\(\boldsymbol{\epsilon}\) is odd. The function
\(\boldsymbol{\epsilon}\mapsto\boldsymbol{\psi}_{\beta}^{\boldsymbol{\mu}}(\boldsymbol{\epsilon};\boldsymbol{\Sigma})\)
is odd for every \(\boldsymbol{\Sigma}\), so its derivatives with
respect to the elements of \(\boldsymbol{\Sigma}\) are odd functions of
\(\boldsymbol{\epsilon}\), and the product of an odd function and an
even function is odd. For \(\beta>0\) all these functions are bounded,
because they are products of polynomials in \(\boldsymbol{\epsilon}\)
and \(w_{\beta}(\boldsymbol{\epsilon};\boldsymbol{\Sigma})\), and the
expectation of a bounded odd function of a random vector which is
symmetric about the origin is zero. The second set of identities follows
from the first, from
\(\partial\boldsymbol{\epsilon}_{i}(\boldsymbol{B})/\partial\operatorname{vec}^{\top}(\boldsymbol{B})=-\boldsymbol{I}_{p}\otimes\boldsymbol{x}_{i}^{\top}\)
and from the independence of the errors.

The first two identities of Lemma~\ref{lem-parity} concern the complete
estimating functions, so they include the term with the second
derivatives of \(\log f_{i,\boldsymbol{\theta}}\) which appears in the
expected derivative of the estimating function when the density of the
errors is not normal.

\begin{lemma}[]\protect\hypertarget{lem-uniform}{}\label{lem-uniform}

Let \(\beta>0\), assume (A2), let the errors be independent, identically
distributed and symmetric about the origin, and let \(\mathcal{N}\) be a
compact set of positive definite matrices. Then, with
\(\boldsymbol{\theta}=(\operatorname{vec}^{\top}(\boldsymbol{B}_{0}),\operatorname{vech}^{\top}(\boldsymbol{\Sigma}))^{\top}\),
\[
\sup_{\boldsymbol{\Sigma}\in\mathcal{N}}\left\Vert\frac{\partial}{\partial\operatorname{vec}^{\top}(\boldsymbol{B})}\boldsymbol{U}_{\beta,n}^{\boldsymbol{\Sigma}}(\boldsymbol{\theta})\right\Vert\underset{n\rightarrow\infty}{\overset{P}{\longrightarrow}}0,
\qquad
\sup_{\boldsymbol{\Sigma}\in\mathcal{N}}\left\Vert\frac{\partial}{\partial\operatorname{vech}^{\top}(\boldsymbol{\Sigma})}\boldsymbol{U}_{\beta,n}^{\boldsymbol{B}}(\boldsymbol{\theta})\right\Vert\underset{n\rightarrow\infty}{\overset{P}{\longrightarrow}}0.
\] Moreover, if \(h(\boldsymbol{\epsilon};\boldsymbol{\Sigma})\) is a
real function which is bounded and has bounded first derivatives on
\(\mathbb{R}^{p}\times\mathcal{N}\), (A3) holds and
\(\boldsymbol{\Sigma}_{\beta}(g)\) is an interior point of
\(\mathcal{N}\), then \[
\frac{1}{n}\sum_{i=1}^{n}h(\boldsymbol{\epsilon}_{i}(\widetilde{\boldsymbol{B}}_{\beta});\widetilde{\boldsymbol{\Sigma}}_{\beta})-\operatorname{E}\left[h(\boldsymbol{\epsilon}_{1};\boldsymbol{\Sigma}_{\beta}(g))\right]\underset{n\rightarrow\infty}{\overset{P}{\longrightarrow}}0.
\]

\end{lemma}

Proof. Let \(\boldsymbol{D}_{n}(\boldsymbol{\Sigma})\) denote the first
matrix of derivatives, so that
\(\boldsymbol{D}_{n}(\boldsymbol{\Sigma})=-\frac{1}{n}\sum_{i=1}^{n}\boldsymbol{h}_{\beta}(\boldsymbol{\epsilon}_{i};\boldsymbol{\Sigma})(\boldsymbol{I}_{p}\otimes\boldsymbol{x}_{i}^{\top})\)
with
\(\boldsymbol{h}_{\beta}(\boldsymbol{\epsilon};\boldsymbol{\Sigma})=\partial\boldsymbol{\psi}_{\beta}^{\boldsymbol{\Sigma}}(\boldsymbol{\epsilon};\boldsymbol{\Sigma})/\partial\boldsymbol{\epsilon}^{\top}\).
The elements of \(\boldsymbol{h}_{\beta}\) and of its derivatives with
respect to \(\boldsymbol{\Sigma}\) are products of polynomials in
\(\boldsymbol{\epsilon}\), of
\(w_{\beta}(\boldsymbol{\epsilon};\boldsymbol{\Sigma})\) and of
continuous functions of \(\boldsymbol{\Sigma}\), so they are bounded on
\(\mathbb{R}^{p}\times\mathcal{N}\) by a constant \(C\). By
Lemma~\ref{lem-parity},
\(\operatorname{E}[\boldsymbol{D}_{n}(\boldsymbol{\Sigma})]=\boldsymbol{0}\),
and by the independence of the errors the variance of each element of
\(\boldsymbol{D}_{n}(\boldsymbol{\Sigma})\) is at most
\(C^{2}n^{-2}\sum_{i=1}^{n}\Vert\boldsymbol{x}_{i}\Vert^{2}\), which
tends to zero by (A2). By Chebyshev's inequality
\(\boldsymbol{D}_{n}(\boldsymbol{\Sigma})\) converges to
\(\boldsymbol{0}\) in probability, as \(n\rightarrow\infty\), for each
\(\boldsymbol{\Sigma}\). Furthermore
\(\Vert\boldsymbol{D}_{n}(\boldsymbol{\Sigma})-\boldsymbol{D}_{n}(\boldsymbol{\Sigma}^{\prime})\Vert\leq C\Vert\boldsymbol{\Sigma}-\boldsymbol{\Sigma}^{\prime}\Vert\sup_{i\geq1}\Vert\boldsymbol{x}_{i}\Vert\)
for \(\boldsymbol{\Sigma}\) and \(\boldsymbol{\Sigma}^{\prime}\) in a
convex compact set of positive definite matrices which contains
\(\mathcal{N}\), enlarging \(C\) if necessary. Given \(\delta>0\),
\(\mathcal{N}\) is covered by a finite number of balls of radius
\(\delta\), the supremum over \(\mathcal{N}\) is bounded by the maximum
over the centres of the balls plus
\(C\delta\sup_{i\geq1}\Vert\boldsymbol{x}_{i}\Vert\), and the first
statement follows. The second one is proved in the same way. For the
third one, on the event
\(\widetilde{\boldsymbol{\Sigma}}_{\beta}\in\mathcal{N}\), whose
probability tends to one, the mean value theorem and the bounds of the
derivatives of \(h\) give \[
\left\vert\frac{1}{n}\sum_{i=1}^{n}h(\boldsymbol{\epsilon}_{i}(\widetilde{\boldsymbol{B}}_{\beta});\widetilde{\boldsymbol{\Sigma}}_{\beta})-\frac{1}{n}\sum_{i=1}^{n}h(\boldsymbol{\epsilon}_{i};\boldsymbol{\Sigma}_{\beta}(g))\right\vert\leq C\left(\sup_{i\geq1}\Vert\boldsymbol{x}_{i}\Vert\,\Vert\widetilde{\boldsymbol{B}}_{\beta}-\boldsymbol{B}_{0}\Vert+\Vert\widetilde{\boldsymbol{\Sigma}}_{\beta}-\boldsymbol{\Sigma}_{\beta}(g)\Vert\right),
\] whose right-hand side converges to zero in probability, as
\(n\rightarrow\infty\), by (A3), and the weak law of large numbers
applies to the bounded, independent and identically distributed
variables
\(h(\boldsymbol{\epsilon}_{i};\boldsymbol{\Sigma}_{\beta}(g))\).

\subsection*{\texorpdfstring{Proof of Theorem
\ref{thm-reg}}{Proof of Theorem }}\label{proof-of-theorem--thm-reg}
\addcontentsline{toc}{subsection}{Proof of Theorem \ref{thm-reg}}

Under the null hypothesis the scatter matrices allowed are written
\(\boldsymbol{\Sigma}(\boldsymbol{\zeta})\), where
\(\boldsymbol{\zeta}\) is the vector of nuisance parameters of the
scatter matrix, its \(p\) diagonal elements and, when it is unknown, the
common correlation;
\(\boldsymbol{M}_{\boldsymbol{\Sigma}}(\boldsymbol{\zeta})=\partial\operatorname{vech}(\boldsymbol{\Sigma}(\boldsymbol{\zeta}))/\partial\boldsymbol{\zeta}^{\top}\),
and \(\boldsymbol{\zeta}_{\beta}\) is such that
\(\boldsymbol{\Sigma}(\boldsymbol{\zeta}_{\beta})=\boldsymbol{\Sigma}_{\beta}(g)\).
Write
\(\boldsymbol{\Delta}_{\boldsymbol{B}}=\operatorname{vec}(\widetilde{\boldsymbol{B}}_{\beta}-\boldsymbol{B}_{0})\),
\(\boldsymbol{\Delta}_{\boldsymbol{\zeta}}=\widetilde{\boldsymbol{\zeta}}_{\beta}-\boldsymbol{\zeta}_{\beta}\),
\(\boldsymbol{U}_{n}^{\boldsymbol{B}}(\boldsymbol{B},\boldsymbol{\zeta})\)
and
\(\boldsymbol{U}_{n}^{\boldsymbol{\Sigma}}(\boldsymbol{B},\boldsymbol{\zeta})\)
for the two components of the \(\beta\)-score at
\(\boldsymbol{\Sigma}=\boldsymbol{\Sigma}(\boldsymbol{\zeta})\), and
\(\boldsymbol{T}_{n}(\boldsymbol{B},\boldsymbol{\zeta})=\boldsymbol{M}_{\boldsymbol{\Sigma}}^{\top}(\boldsymbol{\zeta})\boldsymbol{U}_{n}^{\boldsymbol{\Sigma}}(\boldsymbol{B},\boldsymbol{\zeta})\).
The restricted estimator satisfies
\(\boldsymbol{U}_{n}^{\boldsymbol{B}}(\widetilde{\boldsymbol{B}}_{\beta},\widetilde{\boldsymbol{\zeta}}_{\beta})=\boldsymbol{0}\)
and
\(\boldsymbol{T}_{n}(\widetilde{\boldsymbol{B}}_{\beta},\widetilde{\boldsymbol{\zeta}}_{\beta})=\boldsymbol{0}\).
Under the null hypothesis the functional
\(\boldsymbol{\theta}_{\beta}(g)\) satisfies the restrictions, so that
\(\operatorname{E}[\boldsymbol{\psi}_{\beta}^{\boldsymbol{\Sigma}}(\boldsymbol{\epsilon}_{1};\boldsymbol{\Sigma}_{\beta}(g))]=\boldsymbol{0}\),
and
\(\operatorname{E}[\boldsymbol{\psi}_{\beta}^{\boldsymbol{\mu}}(\boldsymbol{\epsilon}_{1};\boldsymbol{\Sigma}_{\beta}(g))]=\boldsymbol{0}_{p}\)
by Lemma~\ref{lem-parity}.

Expanding the two estimating functions about
\((\boldsymbol{B}_{0},\boldsymbol{\zeta}_{\beta})\),
\begin{equation}\protect\phantomsection\label{eq-expansion}{
\begin{aligned}\boldsymbol{0}&=\boldsymbol{U}_{n}^{\boldsymbol{B}}(\boldsymbol{B}_{0},\boldsymbol{\zeta}_{\beta})+\left(\boldsymbol{A}_{n}^{\boldsymbol{B}\boldsymbol{B}}+\boldsymbol{R}_{n}^{\boldsymbol{B}\boldsymbol{B}}\right)\boldsymbol{\Delta}_{\boldsymbol{B}}+\left(\boldsymbol{A}_{n}^{\boldsymbol{B}\boldsymbol{\zeta}}+\boldsymbol{R}_{n}^{\boldsymbol{B}\boldsymbol{\zeta}}\right)\boldsymbol{\Delta}_{\boldsymbol{\zeta}},\\ \boldsymbol{0}&=\boldsymbol{T}_{n}(\boldsymbol{B}_{0},\boldsymbol{\zeta}_{\beta})+\left(\boldsymbol{A}_{n}^{\boldsymbol{\zeta}\boldsymbol{B}}+\boldsymbol{R}_{n}^{\boldsymbol{\zeta}\boldsymbol{B}}\right)\boldsymbol{\Delta}_{\boldsymbol{B}}+\left(\boldsymbol{A}_{n}^{\boldsymbol{\zeta}\boldsymbol{\zeta}}+\boldsymbol{R}_{n}^{\boldsymbol{\zeta}\boldsymbol{\zeta}}\right)\boldsymbol{\Delta}_{\boldsymbol{\zeta}},\end{aligned}
}\end{equation} where the matrices \(\boldsymbol{A}_{n}\) are the
matrices of first derivatives at
\((\boldsymbol{B}_{0},\boldsymbol{\zeta}_{\beta})\) and each remainder
\(\boldsymbol{R}_{n}\) is the difference between the average of the
corresponding matrix of derivatives along the segment which joins
\((\boldsymbol{B}_{0},\boldsymbol{\zeta}_{\beta})\) and
\((\widetilde{\boldsymbol{B}}_{\beta},\widetilde{\boldsymbol{\zeta}}_{\beta})\)
and its value at \((\boldsymbol{B}_{0},\boldsymbol{\zeta}_{\beta})\).
For \(\beta>0\) the second derivatives of
\(\boldsymbol{\psi}_{\beta}^{\boldsymbol{\mu}}\) and
\(\boldsymbol{\psi}_{\beta}^{\boldsymbol{\Sigma}}\) with respect to
\(\boldsymbol{\epsilon}\) and \(\boldsymbol{\Sigma}\) are bounded on
\(\mathbb{R}^{p}\times\mathcal{N}\), with \(\mathcal{N}\) a compact
neighbourhood of \(\boldsymbol{\Sigma}_{\beta}(g)\), and the design is
bounded by (A2), so that on the event
\(\widetilde{\boldsymbol{\Sigma}}_{\beta}\in\mathcal{N}\) each remainder
satisfies
\(\Vert\boldsymbol{R}_{n}\Vert\leq C(\Vert\boldsymbol{\Delta}_{\boldsymbol{B}}\Vert+\Vert\boldsymbol{\Delta}_{\boldsymbol{\zeta}}\Vert)\)
for a constant \(C\), and therefore, by (A3), each
\(\boldsymbol{R}_{n}\) converges to \(\boldsymbol{0}\) in probability as
\(n\rightarrow\infty\).

By Lemma~\ref{lem-uniform},
\(\boldsymbol{A}_{n}^{\boldsymbol{B}\boldsymbol{\zeta}}\) and
\(\boldsymbol{A}_{n}^{\boldsymbol{\zeta}\boldsymbol{B}}\) converge to
\(\boldsymbol{0}\) in probability as \(n\rightarrow\infty\). Since the
distribution of the errors is elliptical,
\(\operatorname{E}[\partial\boldsymbol{\psi}_{\beta}^{\boldsymbol{\mu}}(\boldsymbol{\epsilon}_{1};\boldsymbol{\Sigma}_{\beta}(g))/\partial\boldsymbol{\epsilon}^{\top}]=\lambda\boldsymbol{\Sigma}_{0}^{-1}\)
for a scalar \(\lambda\), and by the weak law of large numbers for
bounded independent variables and (A2),
\(\boldsymbol{A}_{n}^{\boldsymbol{B}\boldsymbol{B}}\) converges in
probability, as \(n\rightarrow\infty\), to
\(-\lambda\boldsymbol{\Sigma}_{0}^{-1}\otimes\boldsymbol{Q}\). The
matrix \(\boldsymbol{A}_{n}^{\boldsymbol{\zeta}\boldsymbol{\zeta}}\) is
an average of bounded, independent and identically distributed functions
of the errors which does not involve the design matrix, and it converges
in probability, as \(n\rightarrow\infty\), to
\(-\boldsymbol{M}_{\boldsymbol{\Sigma}}^{\top}\boldsymbol{J}_{g}^{\boldsymbol{\Sigma}}\boldsymbol{M}_{\boldsymbol{\Sigma}}\),
with
\(\boldsymbol{M}_{\boldsymbol{\Sigma}}=\boldsymbol{M}_{\boldsymbol{\Sigma}}(\boldsymbol{\zeta}_{\beta})\)
and
\(\boldsymbol{J}_{g}^{\boldsymbol{\Sigma}}=-\operatorname{E}[\partial\boldsymbol{\psi}_{\beta}^{\boldsymbol{\Sigma}}(\boldsymbol{\epsilon}_{1};\boldsymbol{\Sigma}_{\beta}(g))/\partial\operatorname{vech}^{\top}(\boldsymbol{\Sigma})]\),
the block for the scatter matrix of the matrix \(\boldsymbol{J}_{g}\) of
Martín and Marín (2026); the term with the derivatives of
\(\boldsymbol{M}_{\boldsymbol{\Sigma}}^{\top}(\boldsymbol{\zeta})\)
vanishes in the limit because
\(\operatorname{E}[\boldsymbol{\psi}_{\beta}^{\boldsymbol{\Sigma}}(\boldsymbol{\epsilon}_{1};\boldsymbol{\Sigma}_{\beta}(g))]=\boldsymbol{0}\).
By (A1), \(\lambda\neq0\) and
\(\boldsymbol{M}_{\boldsymbol{\Sigma}}^{\top}\boldsymbol{J}_{g}^{\boldsymbol{\Sigma}}\boldsymbol{M}_{\boldsymbol{\Sigma}}\)
is nonsingular. The vectors
\(\sqrt{n}\,\boldsymbol{U}_{n}^{\boldsymbol{B}}(\boldsymbol{B}_{0},\boldsymbol{\zeta}_{\beta})\)
and
\(\sqrt{n}\,\boldsymbol{T}_{n}(\boldsymbol{B}_{0},\boldsymbol{\zeta}_{\beta})\)
have mean zero and bounded variance-covariance matrices, so they are
bounded in probability. The matrix of the linear system
(\ref{eq-expansion}) converges in probability to a nonsingular block
diagonal matrix, hence \(\sqrt{n}\boldsymbol{\Delta}_{\boldsymbol{B}}\)
and \(\sqrt{n}\boldsymbol{\Delta}_{\boldsymbol{\zeta}}\) are bounded in
probability, and the second equation gives \[
\sqrt{n}\boldsymbol{\Delta}_{\boldsymbol{\zeta}}=\left(\boldsymbol{M}_{\boldsymbol{\Sigma}}^{\top}\boldsymbol{J}_{g}^{\boldsymbol{\Sigma}}\boldsymbol{M}_{\boldsymbol{\Sigma}}\right)^{-1}\boldsymbol{M}_{\boldsymbol{\Sigma}}^{\top}\boldsymbol{V}_{n}+\boldsymbol{R}_{1,n},
\qquad
\boldsymbol{V}_{n}=\frac{1}{\sqrt{n}}\sum_{i=1}^{n}\boldsymbol{\psi}_{\beta}^{\boldsymbol{\Sigma}}(\boldsymbol{\epsilon}_{i};\boldsymbol{\Sigma}_{\beta}(g)),
\] with \(\boldsymbol{R}_{1,n}\) converging to \(\boldsymbol{0}\) in
probability as \(n\rightarrow\infty\). The same expansion applied to
\(\boldsymbol{U}_{n}^{\boldsymbol{\Sigma}}\), Lemma~\ref{lem-uniform}
and the boundedness in probability of
\(\sqrt{n}\boldsymbol{\Delta}_{\boldsymbol{B}}\) give
\begin{equation}\protect\phantomsection\label{eq-scoreexp}{
\sqrt{n}\,\boldsymbol{U}_{n}^{\boldsymbol{\Sigma}}(\widetilde{\boldsymbol{B}}_{\beta},\widetilde{\boldsymbol{\zeta}}_{\beta})=\left(\boldsymbol{I}-\boldsymbol{J}_{g}^{\boldsymbol{\Sigma}}\boldsymbol{M}_{\boldsymbol{\Sigma}}\left(\boldsymbol{M}_{\boldsymbol{\Sigma}}^{\top}\boldsymbol{J}_{g}^{\boldsymbol{\Sigma}}\boldsymbol{M}_{\boldsymbol{\Sigma}}\right)^{-1}\boldsymbol{M}_{\boldsymbol{\Sigma}}^{\top}\right)\boldsymbol{V}_{n}+\boldsymbol{R}_{2,n},
}\end{equation} with \(\boldsymbol{R}_{2,n}\) converging to
\(\boldsymbol{0}\) in probability as \(n\rightarrow\infty\). Neither
\(\boldsymbol{V}_{n}\) nor the matrix in (\ref{eq-scoreexp}) depends on
the design matrix or on \(\boldsymbol{B}_{0}\); the matrix is the block
for the scatter matrix of the matrix \(\boldsymbol{P}_{g}\) of Martín
and Marín (2026).

By (\ref{eq-US}) and (\ref{eq-Stilde}),
\(\operatorname{vec}(\widetilde{\boldsymbol{S}}_{\boldsymbol{\epsilon},\beta}-\widetilde{\boldsymbol{\Sigma}}_{\beta})\)
is a linear function of
\(\boldsymbol{U}_{n}^{\boldsymbol{\Sigma}}(\widetilde{\boldsymbol{B}}_{\beta},\widetilde{\boldsymbol{\zeta}}_{\beta})\)
whose coefficients are continuous functions of
\(\widetilde{\boldsymbol{\zeta}}_{\beta}\) and
\(\widetilde{\kappa}_{0}(p,\beta)\), and \[
\widetilde{R}_{\beta,n}=n\,\widetilde{\kappa}_{0}^{2}(p,\beta)\kappa_{1}^{-1}(p,\beta)\operatorname{vec}^{\top}(\widetilde{\boldsymbol{S}}_{\boldsymbol{\epsilon},\beta}-\widetilde{\boldsymbol{\Sigma}}_{\beta})(\widetilde{\boldsymbol{\Sigma}}_{\beta}^{-1}\otimes\widetilde{\boldsymbol{\Sigma}}_{\beta}^{-1})\operatorname{vec}(\widetilde{\boldsymbol{S}}_{\boldsymbol{\epsilon},\beta}-\widetilde{\boldsymbol{\Sigma}}_{\beta}),
\] because
\(\operatorname{trace}((\widetilde{\boldsymbol{\Sigma}}_{\beta}^{-1}\widetilde{\boldsymbol{S}}_{\boldsymbol{\epsilon},\beta}-\boldsymbol{I}_{p})^{2})=\operatorname{trace}((\widetilde{\boldsymbol{R}}_{\beta}^{-1}\widetilde{\boldsymbol{R}}_{\boldsymbol{\epsilon},\beta}-\boldsymbol{I}_{p})^{2})\).
Hence \(\widetilde{R}_{\beta,n}\) is a quadratic form in
\(\sqrt{n}\,\boldsymbol{U}_{n}^{\boldsymbol{\Sigma}}(\widetilde{\boldsymbol{B}}_{\beta},\widetilde{\boldsymbol{\zeta}}_{\beta})\)
whose matrix is a continuous function of
\((\widetilde{\boldsymbol{\zeta}}_{\beta},\widetilde{\kappa}_{0}(p,\beta))\).
By (A3) and the third statement of Lemma~\ref{lem-uniform} with
\(h=w_{\beta}\), this pair converges in probability, as
\(n\rightarrow\infty\), to a limit which does not depend on the design
matrix. With (\ref{eq-scoreexp}),
\begin{equation}\protect\phantomsection\label{eq-quadratic}{
\widetilde{R}_{\beta,n}=\boldsymbol{V}_{n}^{\top}\boldsymbol{C}\boldsymbol{V}_{n}+R_{3,n},
}\end{equation} with \(R_{3,n}\) converging to zero in probability as
\(n\rightarrow\infty\), where \(\boldsymbol{C}\) is a fixed matrix which
depends on \(\beta\), \(g\), \(\boldsymbol{\Sigma}_{0}\) and the
hypothesis only.

The independent and identically distributed model with unknown location
is the case \(q=0\), for which (A2) holds with \(\boldsymbol{Q}=1\), and
for it (\ref{eq-R}) is the test-statistic of Martín and Marín (2026).
Applying (\ref{eq-quadratic}) to the sample
\(\boldsymbol{\epsilon}_{1},\ldots,\boldsymbol{\epsilon}_{n}\), for
which \(\boldsymbol{V}_{n}\) is the same random vector,
\(\widetilde{R}_{\beta,n}^{\,0}=\boldsymbol{V}_{n}^{\top}\boldsymbol{C}\boldsymbol{V}_{n}+R_{4,n}\)
with \(R_{4,n}\) converging to zero in probability as
\(n\rightarrow\infty\), and the first part of (\ref{eq-limit}) follows
by subtraction. The second part follows from the first and Theorem 5 of
Martín and Marín (2026). The summands of \(\widehat{\tau}\) are bounded
functions of the residuals and of
\(\widetilde{\boldsymbol{\Sigma}}_{\beta}\) with bounded first
derivatives, so by the third statement of Lemma~\ref{lem-uniform}
\(\widehat{\tau}\) has the same limit in probability as in the
independent and identically distributed case, which is \(\tau(\beta,g)\)
by Theorem 8 of Martín and Marín (2026), and (\ref{eq-limitstar})
follows from Slutsky's theorem.

\subsection*{\texorpdfstring{Proof of Proposition
\ref{prp-root}}{Proof of Proposition }}\label{proof-of-proposition--prp-root}
\addcontentsline{toc}{subsection}{Proof of Proposition \ref{prp-root}}

The notation of the proof of Theorem \ref{thm-reg} is used, and all the
limits are taken as \(n\rightarrow\infty\). Let
\(\boldsymbol{\eta}=(\operatorname{vec}^{\top}(\boldsymbol{B}-\boldsymbol{B}_{0}),(\boldsymbol{\zeta}-\boldsymbol{\zeta}_{\beta})^{\top})^{\top}\),
let \(\boldsymbol{G}_{n}(\boldsymbol{\eta})\) be the vector formed by
\(\boldsymbol{U}_{n}^{\boldsymbol{B}}(\boldsymbol{B},\boldsymbol{\zeta})\)
and \(\boldsymbol{T}_{n}(\boldsymbol{B},\boldsymbol{\zeta})\), so that
the solutions of the estimating equations of the restricted estimator
are the solutions of
\(\boldsymbol{G}_{n}(\boldsymbol{\eta})=\boldsymbol{0}\), and let
\(\boldsymbol{\Gamma}_{n}(\boldsymbol{\eta})=\partial\boldsymbol{G}_{n}(\boldsymbol{\eta})/\partial\boldsymbol{\eta}^{\top}\)
and \[
\boldsymbol{\Gamma}=\begin{pmatrix}
-\lambda\boldsymbol{\Sigma}_{0}^{-1}\otimes\boldsymbol{Q} & \boldsymbol{0}\\
\boldsymbol{0} & -\boldsymbol{M}_{\boldsymbol{\Sigma}}^{\top}\boldsymbol{J}_{g}^{\boldsymbol{\Sigma}}\boldsymbol{M}_{\boldsymbol{\Sigma}}
\end{pmatrix},
\] which is nonsingular by (A1), \(\boldsymbol{\Sigma}_{0}\) and
\(\boldsymbol{Q}\) being positive definite. In a neighbourhood of
\(\boldsymbol{\zeta}_{\beta}\) the difference
\(\Vert\boldsymbol{\Sigma}(\boldsymbol{\zeta})-\boldsymbol{\Sigma}_{\beta}(g)\Vert\)
is bounded by a constant times
\(\Vert\boldsymbol{\zeta}-\boldsymbol{\zeta}_{\beta}\Vert\), and
conversely, so that it is sufficient to prove the statements for
\(\boldsymbol{\eta}\).

The vector \(\sqrt{n}\,\boldsymbol{G}_{n}(\boldsymbol{0})\) has mean
zero, by Lemma \ref{lem-parity} and because the functional satisfies the
restrictions, and the sum of the variances of its elements is not
greater than a constant times
\(1+\frac{1}{n}\sum_{i=1}^{n}\Vert\boldsymbol{x}_{i}\Vert^{2}\), the
estimating functions being bounded for \(\beta>0\), which is a bounded
sequence by (A2). By Chebyshev's inequality, given \(\varepsilon>0\)
there exists \(K_{0}>0\) such that
\begin{equation}\protect\phantomsection\label{eq-k0}{
P\left(\Vert\boldsymbol{\Gamma}^{-1}\Vert\,\Vert\sqrt{n}\,\boldsymbol{G}_{n}(\boldsymbol{0})\Vert\leq K_{0}\right)\geq1-\frac{\varepsilon}{2},\qquad n\in\mathbb{N},
}\end{equation} where the norm of a matrix is the one induced by the
Euclidean norm. Let \(K=2K_{0}\) and
\(\mathcal{B}_{n}=\{\boldsymbol{\eta}:\Vert\boldsymbol{\eta}\Vert\leq K/\sqrt{n}\}\),
which for \(n\) large enough is contained in the set in which
\(\boldsymbol{\Sigma}(\boldsymbol{\zeta})\in\mathcal{N}\), with
\(\mathcal{N}\) a compact neighbourhood of
\(\boldsymbol{\Sigma}_{\beta}(g)\) formed by positive definite matrices.

For \(\beta>0\) the second derivatives of
\(\boldsymbol{\psi}_{\beta}^{\boldsymbol{\mu}}\) and
\(\boldsymbol{\psi}_{\beta}^{\boldsymbol{\Sigma}}\) with respect to
\(\boldsymbol{\epsilon}\) and \(\boldsymbol{\Sigma}\) are bounded on
\(\mathbb{R}^{p}\times\mathcal{N}\),
\(\boldsymbol{\Sigma}(\boldsymbol{\zeta})\) is twice continuously
differentiable and the design is bounded by (A2), so that there exists a
constant \(C\) with
\(\Vert\boldsymbol{\Gamma}_{n}(\boldsymbol{\eta})-\boldsymbol{\Gamma}_{n}(\boldsymbol{0})\Vert\leq C\Vert\boldsymbol{\eta}\Vert\)
for every \(\boldsymbol{\eta}\in\mathcal{B}_{n}\) and every \(n\) large
enough. On the other hand, the blocks of
\(\boldsymbol{\Gamma}_{n}(\boldsymbol{0})\) are the matrices
\(\boldsymbol{A}_{n}\) of (\ref{eq-expansion}), and it has been shown in
the proof of Theorem \ref{thm-reg}, without using (A3), that they
converge in probability to the corresponding blocks of
\(\boldsymbol{\Gamma}\). Hence
\begin{equation}\protect\phantomsection\label{eq-unifgamma}{
\sup_{\boldsymbol{\eta}\in\mathcal{B}_{n}}\Vert\boldsymbol{\Gamma}_{n}(\boldsymbol{\eta})-\boldsymbol{\Gamma}\Vert\underset{n\rightarrow\infty}{\overset{P}{\longrightarrow}}0.
}\end{equation}

Let \(\Omega_{n}\) be the event in which the inequality inside
(\ref{eq-k0}) holds and
\(\Vert\boldsymbol{\Gamma}^{-1}\Vert\sup_{\boldsymbol{\eta}\in\mathcal{B}_{n}}\Vert\boldsymbol{\Gamma}_{n}(\boldsymbol{\eta})-\boldsymbol{\Gamma}\Vert\leq\frac{1}{2}\).
By (\ref{eq-k0}) and (\ref{eq-unifgamma}) there exists \(n_{0}\) such
that \(P(\Omega_{n})\geq1-\varepsilon\) for \(n\geq n_{0}\). Consider
the continuous function
\(\boldsymbol{h}_{n}(\boldsymbol{\eta})=\boldsymbol{\eta}-\boldsymbol{\Gamma}^{-1}\boldsymbol{G}_{n}(\boldsymbol{\eta})\),
whose fixed points are the solutions of
\(\boldsymbol{G}_{n}(\boldsymbol{\eta})=\boldsymbol{0}\). Since
\(\boldsymbol{G}_{n}(\boldsymbol{\eta})=\boldsymbol{G}_{n}(\boldsymbol{0})+\overline{\boldsymbol{\Gamma}}_{n}(\boldsymbol{\eta})\boldsymbol{\eta}\),
with
\(\overline{\boldsymbol{\Gamma}}_{n}(\boldsymbol{\eta})=\int_{0}^{1}\boldsymbol{\Gamma}_{n}(u\boldsymbol{\eta})du\),
\[
\boldsymbol{h}_{n}(\boldsymbol{\eta})=-\boldsymbol{\Gamma}^{-1}\boldsymbol{G}_{n}(\boldsymbol{0})-\boldsymbol{\Gamma}^{-1}\left(\overline{\boldsymbol{\Gamma}}_{n}(\boldsymbol{\eta})-\boldsymbol{\Gamma}\right)\boldsymbol{\eta},
\] and, in \(\Omega_{n}\) and for
\(\boldsymbol{\eta}\in\mathcal{B}_{n}\),
\(\Vert\boldsymbol{h}_{n}(\boldsymbol{\eta})\Vert\leq\frac{K_{0}}{\sqrt{n}}+\frac{1}{2}\frac{K}{\sqrt{n}}=\frac{K}{\sqrt{n}}\).
Therefore \(\boldsymbol{h}_{n}\) maps the closed ball
\(\mathcal{B}_{n}\) into itself and, by the Brouwer fixed point theorem,
it has a fixed point in \(\mathcal{B}_{n}\), which is the first
statement.

The set of solutions of
\(\boldsymbol{G}_{n}(\boldsymbol{\eta})=\boldsymbol{0}\) which belong to
\(\mathcal{B}_{n}\) is compact, so that in \(\Omega_{n}\) there is a
solution with the smallest norm among all the solutions, and its norm is
not greater than \(K/\sqrt{n}\). As \(\varepsilon\) is arbitrary,
\(\sqrt{n}\) times that solution is bounded in probability, and in
particular it converges in probability to zero without the factor
\(\sqrt{n}\), which is (A3).

\section*{References}\label{references}
\addcontentsline{toc}{section}{References}

Alqallaf, F., Van Aelst, S., Yohai, V. J. and Zamar, R. H. (2009).
Propagation of outliers in multivariate data. \emph{The Annals of
Statistics}, \textbf{37}, 311--331.

Basu, A., Ghosh, A., Martín, N. and Pardo, L. (2022). A robust
generalization of the Rao test. \emph{Journal of Business \& Economic
Statistics}, \textbf{40}, 868--879.

Breusch, T. S. and Pagan, A. R. (1980). The Lagrange multiplier test and
its applications to model specification in econometrics. \emph{The
Review of Economic Studies}, \textbf{47}, 239--253.

Canterle, D. R. and Patriota, A. G. (2027). Robust estimation in a
multivariate normal regression model with general parameterization.
\emph{Applied Mathematical Modelling}, \textbf{163}, 117359.

Çetinkaya-Rundel, M., Diez, D., Bray, A., Kim, A. Y., Baumer, B., Ismay,
C., Paterno, N. and Barr, C. (2026). \emph{openintro: Datasets and
Supplemental Functions from `OpenIntro' Textbooks and Labs}. R package
version 2.5.1, doi:10.32614/CRAN.package.openintro.

Cook, R. D. (1977). Detection of influential observation in linear
regression. \emph{Technometrics}, \textbf{19}, 15--18.

Fernández, C. and Steel, M. F. J. (1999). Multivariate Student-\(t\)
regression models: pitfalls and inference. \emph{Biometrika},
\textbf{86}, 153--167.

Ghosh, A. and Basu, A. (2013). Robust estimation for independent
non-homogeneous observations using density power divergence with
applications to linear regression. \emph{Electronic Journal of
Statistics}, \textbf{7}, 2420--2456.

Halunga, A. G., Orme, C. D. and Yamagata, T. (2017). A
heteroskedasticity robust Breusch--Pagan test for contemporaneous
correlation in dynamic panel data models. \emph{Journal of
Econometrics}, \textbf{198}, 209--230.

Hong, H., Scealy, J. L., Wood, A. T. A. and Yang, Y. (2026). Robust
regression for spherical data in an extrinsic semiparametric framework.
\emph{Biometrika}, asag079.

Kleiber, C. and Zeileis, A. (2010). The Grunfeld data at 50.
\emph{German Economic Review}, \textbf{11}, 404--417.

Martín, N. (2026). Robust Breusch--Pagan and Koenker tests for
heteroscedasticity under outliers and non-normal errors.
arXiv:2301.07245v2.

Martín, N. and Almaraz, E. (2026). Rao's score tests on correlation
matrices. arXiv:2012.14238v3.

Martín, N. and Marín, J. M. (2026). Robust Rao's score tests on
correlation matrices under elliptical distributions. arXiv:2612.12504v1.

Moscone, F. and Tosetti, E. (2009). A review and comparison of tests of
cross-section independence in panels. \emph{Journal of Economic
Surveys}, \textbf{23}, 528--561.

National Center for Education Statistics (2006). \emph{High School and
Beyond, 1980: A Longitudinal Survey of Students in the United States}
(ICPSR 7896), version 2. Inter-university Consortium for Political and
Social Research, doi:10.3886/ICPSR07896.v2.

Peremans, K. and Van Aelst, S. (2018). Robust inference for seemingly
unrelated regression models. \emph{Journal of Multivariate Analysis},
\textbf{167}, 212--224.

Rousseeuw, P. J. (1984). Least median of squares regression.
\emph{Journal of the American Statistical Association}, \textbf{79},
871--880.

Zellner, A. (1962). An efficient method of estimating seemingly
unrelated regressions and tests for aggregation bias. \emph{Journal of
the American Statistical Association}, \textbf{57}, 348--368.

\end{document}